\documentclass[aps,prx,amsmath,amssymb,superscriptaddress,twocolumn]{revtex4-2}

\usepackage{graphicx}
\usepackage{dcolumn}
\usepackage{amssymb}
\usepackage{natbib}
\usepackage{xfrac}
\usepackage{epstopdf}
\usepackage{float}
\usepackage{xspace}
\usepackage{bm}
\usepackage{subfigure}
\usepackage{multirow}
\usepackage{soul}
\usepackage{mathrsfs}
\usepackage{placeins}
\usepackage[normalem]{ulem}
\usepackage[usenames,dvipsnames]{color}
\usepackage[colorlinks=true,linkcolor=blue,citecolor=blue,urlcolor=blue]{hyperref}

\newcommand{\cco}{CoCr$_2$O$_4$\xspace}
\newcommand{\tbmno}{TbMnO$_3$\xspace}

\newcommand{\jbb}{$J_\mathrm{Cr\text{--}Cr}$\xspace}
\newcommand{\jab}{$J_\mathrm{Co\text{--}Cr}$\xspace}
\newcommand{\jaa}{$J_\mathrm{Co\text{--}Co}$\xspace}

\newcommand{\jbbm}{J_\mathrm{Cr\text{--}Cr}}
\newcommand{\jabm}{J_\mathrm{Co\text{--}Cr}}
\newcommand{\jaam}{J_\mathrm{Co\text{--}Co}}
\newcommand{\ang}{\AA \xspace}

\newcommand{\editor}[2]{%
  \expandafter\newcommand\csname #1note\endcsname[1]{%
    \textcolor{#2}{(\textbf{#1:} ##1)}}%
  \expandafter\newcommand\csname #1\endcsname[1]{%
    \textcolor{#2}{##1}}%
  \expandafter\newcommand\csname #1cancel\endcsname[1]{%
    \textcolor{#2}{\sout{##1}}}%
  \expandafter\newcommand\csname #1change\endcsname[2]{%
    \textcolor{#2}{\sout{##1} ##2}}%
  \newenvironment{#1text}{\color{#2}}{\color{black}}
}

\editor{IT}{red}
\editor{DT}{blue}
\editor{FS}{green}
\definecolor{purple}{rgb}{0.5,0,0.5}
\editor{EB}{purple}

\begin{document}

\title{Origin of magnetoelectricity in a multiferroic oxide with spin liquid-like correlations}

\author{David~W.~Tam}
\email{tamd@ill.fr}
\affiliation{Institut Laue-Langevin, 71 avenue des Martyrs, 38042 Grenoble Cedex 9, France}
\affiliation{PSI Center for Neutron and Muon Sciences, 5232 Villigen PSI, Switzerland}

\author{Ermanno~Botti}
\affiliation{PSI Center for Scientific Computing, Theory, and Data, Paul Scherrer Institute, 5232 Villigen PSI, Switzerland}
\affiliation{Institute of Physics, \'Ecole Polytechnique F\'ed\'erale de Lausanne (EPFL), CH-1015 Lausanne, Switzerland}

\author{Flaviano~José~dos~Santos}
\affiliation{Centro Brasileiro de Pesquisas Físicas (CBPF), Rua Dr. Xavier Sigaud 150, Urca, Rio de Janeiro - RJ, 22290-180, Brazil}
\affiliation{PSI Center for Scientific Computing, Theory, and Data, Paul Scherrer Institute, 5232 Villigen PSI, Switzerland}

\author{Christof~Niedermayer}
\affiliation{PSI Center for Neutron and Muon Sciences, 5232 Villigen PSI, Switzerland}

\author{David~Voneshen}
\affiliation{ISIS Facility, Rutherford Appleton Laboratory, STFC, Chilton, Didcot OX11 0QX, United Kingdom}
\affiliation{Department of Physics, Royal Holloway University of London, Egham, TW20 0EX, UK}

\author{Alexandra~A.~Turrini}
\affiliation{PSI Center for Neutron and Muon Sciences, 5232 Villigen PSI, Switzerland}
\affiliation{Laboratory for Quantum Magnetism, Institute of Physics, École Polytechnique Fédérale de Lausanne (EPFL), CH-1015 Lausanne, Switzerland}

\author{Bertrand~Roessli}
\affiliation{PSI Center for Neutron and Muon Sciences, 5232 Villigen PSI, Switzerland}

\author{Ryusuke~Misawa}
\affiliation{Department of Advanced Materials Science, University of Tokyo, Kashiwa, Chiba 277-8561, Japan}

\author{Tsuyoshi~Kimura}
\affiliation{Department of Advanced Materials Science, University of Tokyo, Kashiwa, Chiba 277-8561, Japan}
\affiliation{Department of Applied Physics, University of Tokyo, Bunkyo-ku, Tokyo 113-8656, Japan}

\author{Iurii~Timrov}
\email{iurii.timrov@psi.ch}
\affiliation{PSI Center for Scientific Computing, Theory, and Data, Paul Scherrer Institute, 5232 Villigen PSI, Switzerland}

\author{Michel~Kenzelmann}
\email{michel.kenzelmann@psi.ch}
\affiliation{PSI Center for Neutron and Muon Sciences, 5232 Villigen PSI, Switzerland}

\date{\today}

\begin{abstract}
Understanding the origin and phenomenology of ferroelectric materials remains of significant interest for technological applications such as computing, nonvolatile memory, low-power electronics, and multifunctional magnetoelectric devices. Ferroelectricity in \cco is associated with a ferrimagnetic spin spiral whose large incommensurate wavevector lies outside the stability region predicted by the classical theory of spinels, pointing to a missing ingredient in the conventional description. Here, we determine the magnetic Hamiltonian of \cco using density-functional theory calculations with Hubbard $U$ corrections. We compute the magnetic exchange interactions using two complementary first-principles approaches: the magnetic force theorem and total-energy differences. The resulting Heisenberg Hamiltonian is used within linear spin-wave theory to calculate the magnon dispersion, which we compare with inelastic neutron scattering measurements on a single crystal. We find that Hubbard $U$ parameters obtained from linear-response theory yield exchange interactions that are substantially underestimated compared with experiment. Agreement with the measured exchange interactions is achieved by empirically reducing the $U$ parameters, which leads to a dramatic enhancement of both the direct Cr--Cr exchange and the Co--Cr superexchange. The enhanced direct exchange gives rise to a liquid-like manifold of low-energy spin fluctuations extending along the entire antiferromagnetic zone boundary at nearly constant wavevector magnitude $|Q|$, characteristic of a spiral spin liquid. The ground-state spiral order emerges at low temperatures when the rotational degeneracy of this manifold is lifted. We establish a hierarchy of magnetic energy scales underlying the magnetoelectric behavior of \cco: a dominant Cr--Cr exchange, a comparably large Co--Cr exchange, and smaller but nonzero Co--Co interactions that stabilize the experimentally observed spiral beyond the classical stability region. Our results also demonstrate the effectiveness of combining the magnetic force theorem and total-energy differences to model noncollinear magnetic states in highly frustrated oxides from first principles.
\end{abstract}

\maketitle

\section{Introduction}
\label{sec:intro}

Multiferroic materials, in which magnetic and ferroelectric order coexist, offer the possibility of controlling electric polarization via magnetic fields (and vice versa), a property with significant potential for low-power memory and logic devices \cite{Eerenstein:2006, Spaldin:2019, Liu:2026}.
Understanding the relationship between the magnetic and electric order parameters remains crucially important for stabilizing and harnessing these capabilities as they gain increasing attention in the community \cite{Liu:2026}. Known multiferroics are categorized in several classes \cite{Khomskii:2009, Sundaresan:2021}.
Strong ``type I'' multiferroics such as BiFeO$_3$ derive from coupling of the $d$ and $s$ electrons~\cite{Khomskii:2009}.
The ``type II'' class of magnetically-driven ferroelectrics contains many materials with a noncollinear magnetic order that breaks inversion symmetry \cite{KHJB05, RLKJ16}.
A classic example of type II is \tbmno, which initially forms a moment-modulated spin density wave order, and ultimately releases the frustration associated with different moment sizes by forming a noncollinear elliptical spiral order at low temperature \cite{KHJB05}.
The coupling between the spiral magnetic order and the ferroelectric order in type II multiferroics can be described phenomenologically by a trilinear free-energy term \cite{KHJB05}.
Microscopically, the mechanism is consistent with an inverse-Dzyaloshinskii-Moriya mechanism, where spin-orbit coupling causes a net displacement of the oxygen atoms \cite{KaNB05, Kimura:2007}.

\begin{figure}[t]
\includegraphics[width=0.4\textwidth]{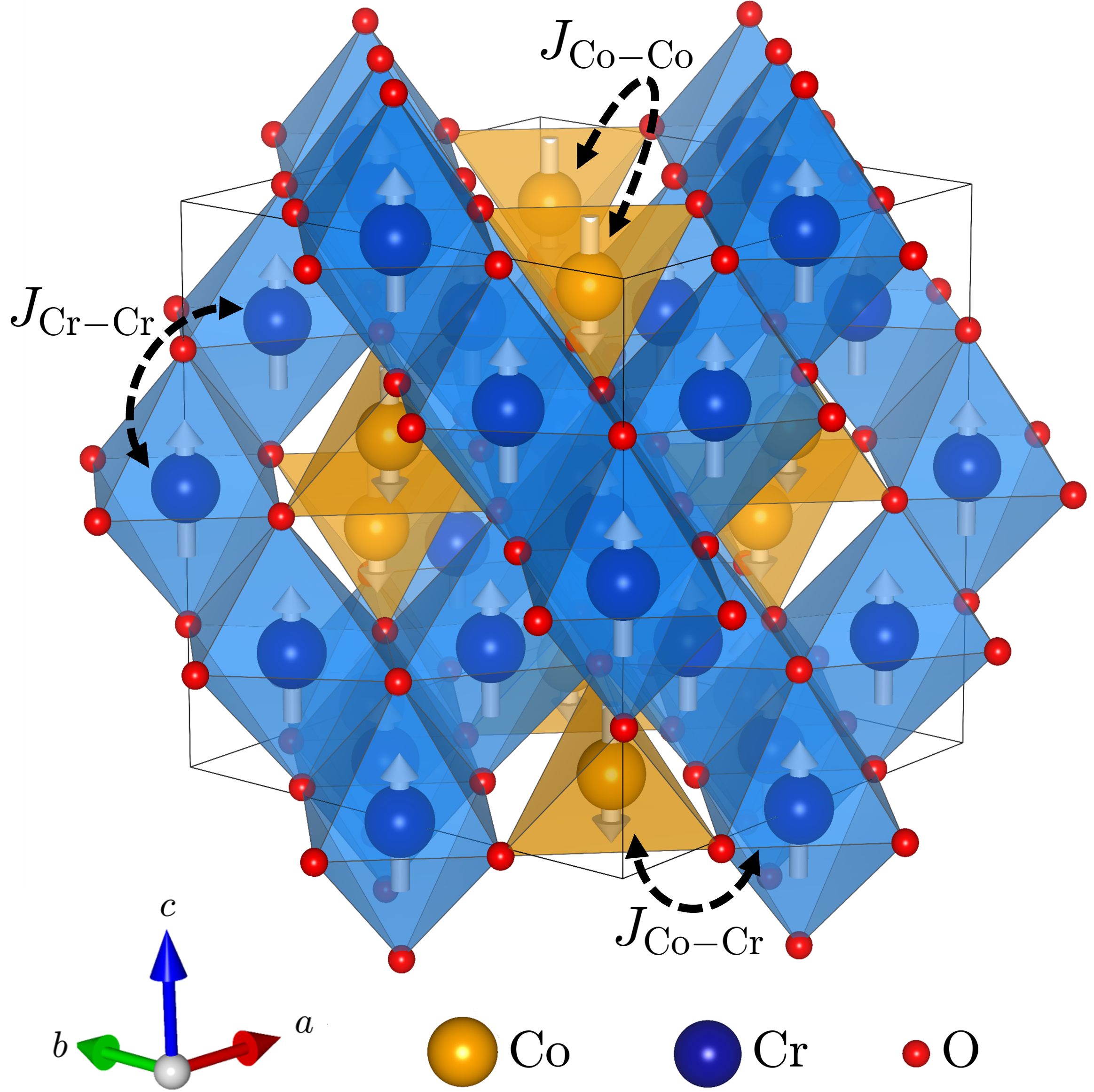}
\caption{Crystal and magnetic structures of \cco in the FiM phase ($25 < T < 90$~K). White arrows indicate the magnetic moments, with all Cr moments (blue spheres) pointing upward and all Co moments (orange spheres) pointing downward. The exchange interactions \jaa, \jbb, and \jab are indicated. The crystal structure was visualized using VESTA~\cite{Momma:2011}.
}
\label{fig-DFT}
\end{figure}

The magnetic Hamiltonian of \tbmno has been shown to contain competing ferromagnetic (FM) and antiferromagnetic (AF) interactions that generate a significant amount of magnetic frustration \cite{SLHH07,SAAH08,HSBO23}.
A very comprehensive neutron scattering study, Ref.~\cite{HSBO23}, concluded that single-ion anisotropy is essential for stabilizing the elliptical spiral configuration at low temperature.
Such an anisotropy creates an energy difference between the two magnetic irreducible representations (irreps) contained in the elliptical spiral, such that they order at different temperatures.
The first ordered phase contains a single magnetic irrep \cite{KHJB05}, whose wavevector evolves continuously for more than 10~K before the second irrep condenses and inversion symmetry is broken \cite{Kimura:2007}, leading to magnetoelectricity.
The presence of the first irrep therefore establishes a distinct trajectory through the free-energy landscape during cooling.
In this way, the wavevector of \tbmno is partially determined by the entropic contribution that is derived from the many frustrated spin configurations with nearly degenerate energies.
Therefore, when the second irrep condenses, the system may remain in a local minimum of the underlying magnetic exchange Hamiltonian.
As a result, it is not clear whether the elliptical spiral order is metastable in \tbmno, as well as in other type-II multiferroics which exhibit a similar wavevector evolution \cite{CBGP04,LLCS16,TKMO22,TOSB25}.

\cco, a cubic spinel oxide, is a type-II multiferroic like \tbmno, but exhibits a ferrimagnetic (FiM) precursor phase at $T_C$=90 K before the simultaneous onset of the noncollinear incommensurate spin spiral order and ferroelectric order at $T_s$=25~K~\cite{Menyuk:1964, Tomiyasu:2004, Yamasaki:2006}.
This situation presents a fundamental difference in the way the multiferroic state is approached through the free-energy landscape in \cco compared to \tbmno.
Specifically, since both irreps in the spiral order appear simultaneously in \cco, the entropic degrees of freedom in the free-energy landscape cannot affect the magnitude of the spiral wavevector.
On the other hand, the anisotropy of the FiM precursor order may provide a new and different ingredient in selecting the magnetic ground state.
Since a precise determination of the magnetic Hamiltonian has remained lacking, it has indeed already been questioned whether the spiral is the true magnetic ground state of \cco \cite{Sundaresan:2021}.

The classical theory of spinels from 1962 \cite{Lyons:1962} characterizes the magnetic ground state in terms of a single parameter $u = \frac{4 \jbbm S_B}{3 \jabm S_A}$, where $J$ and $S$ denote the exchange interactions and spin magnitudes, respectively, on the $A$ and $B$ sublattices  (here $A$=Co, $B$=Cr).
The value of $u$ also uniquely determines a propagation wavevector that is along the [110] axis of the cubic $Fd\bar{3}m$ structure, which according to the classical theory is always the direction of the energetic minimum.
In the case of \cco, its spiral wavevector $\delta=(0.63,0.63,0)$ \cite{Menyuk:1964, Tomiyasu:2004} corresponds to the region where the spiral is unstable according to the classical solution \cite{Lyons:1962}, suggesting that a key ingredient is missing.
This led to a proposal of the presence of ``weak geometrical frustration'', with some experimental evidence that a qualitatively different spiral structure might be stabilized in short-range glassy domains \cite{Tomiyasu:2004}.
First principles modeling efforts also determined that the first-neighbor Co--Co interactions, missing from the classical theory, are also likely to be important \cite{Ederer:2007}.
In the same study, it was also shown that various choices of Hubbard $U$ parameters could dramatically affect the values of the magnetic exchange, and as such, identifying the precise ingredients for stabilization of the long-range spiral order at large incommensurate wavevector could not be conclusively determined.
Moreover, even small values of oxygen-oxygen overlap could result in a relatively large number of distant-neighbor magnetic exchange interactions, whose magnitude could depend sensitively on the degree of covalency  \cite{Dwight:1968}.
Without a complete solution for the magnetic Hamiltonian, it had not been possible to verify the first principles prediction that further-neighbor exchange should be small \cite{Ederer:2007}, and therefore to establish what the missing ingredient might be that can explain the large incommensurability.

In this work, we determine the magnetic Hamiltonian of \cco by combining inelastic neutron scattering (INS) experiments with density-functional theory (DFT)~\cite{Hohenberg:1964, Kohn:1965} calculations including Hubbard $U$ corrections (DFT+$U$)~\cite{Anisimov:1991, Dudarev:1998, Himmetoglu:2014}, thereby establishing a comprehensive microscopic picture of the magnetic interactions underlying its magnetoelectric behavior. We employ two complementary approaches to calculate the magnetic exchange parameters $J$: the magnetic force theorem (MFT)~\cite{Liechtenstein:1987, Katsnelson:2000, Szilva:2023}, which evaluates the exchange interactions from the response of the electronic structure to infinitesimal rotations of the magnetic moments, and the total-energy-differences ($\Delta E$) method~\cite{Xiang:2011, Xiang:2013b, Sabani:2020}, which extracts them from energy differences between distinct collinear magnetic configurations. The two approaches offer complementary advantages: MFT provides an efficient reciprocal-space framework for evaluating exchange interactions over multiple coordination shells, whereas $\Delta E$ enables an accurate assessment of the nearest-neighbor interactions through total-energy calculations. Our MFT calculations reveal that exchange interactions beyond the three nearest-neighbor shells are negligible, while the $\Delta E$ calculations independently corroborate the numerical accuracy of the nearest-neighbor exchange parameters. 

Our key finding is that the empirically optimized Hubbard parameters are substantially smaller than those obtained from first-principles linear-response calculations~\cite{Cococcioni:2005, Timrov:2018}. Specifically, we empirically obtain $U_\mathrm{Co}=4.3$~eV for the Co-$3d$ states and $U_\mathrm{Cr}=2.0$~eV for the Cr-$3d$ states, using L\"owdin-orthonormalized atomic orbitals~\cite{Lowdin:1950} as projectors in the DFT+$U$ calculations. These parameters are optimized to achieve the closest simultaneous agreement between the three calculated nearest-neighbor exchange interactions and their experimentally determined values. Analysis of the orbital-resolved exchange pathways reveals that the Co--Cr interaction, \jab, is mediated exclusively by superexchange, whereas the Cr--Cr interaction, \jbb, receives a substantial contribution from hopping-mediated exchange. 
A reduction of the Hubbard $U$ in DFT+$U$ leads to less localized $3d$ states and enhances the interatomic orbital overlap. As a result, both exchange interactions increase substantially, with the strongest enhancement found for the direct Cr--Cr exchange, \jbb, followed by the Co--Cr superexchange, \jab. To assess the accuracy of the resulting magnetic Hamiltonian, we calculate the magnon dispersion within linear spin-wave theory (LSWT) and compare the simulated neutron scattering spectrum with the experimental data. Remarkably, the experimental spectrum exhibits not only spin-wave cones centered at the Brillouin-zone centers, associated with excitations above the ferrimagnetic (FiM) precursor order, but also a ring-like manifold of magnetic scattering reminiscent of a liquid-like structure factor. The latter is already present at temperatures above the onset of FiM order. Similar liquid-like manifolds, commonly referred to as spiral spin liquids, have been identified in magnetic systems with a diamond sublattice, including several spinels~\cite{Gao:2017, Bergman:2007, Gao:2022a, Andriushin:2025}. Here, we show that the large Cr--Cr exchange interaction, \jbb, provides a natural microscopic mechanism for the emergence of this manifold in \cco. Taken together, our results establish a connection between the reduced Hubbard $U$, the enhancement of hopping-mediated Cr--Cr exchange, and the emergence of an incommensurate spin spiral from a liquid-like manifold of low-energy magnetic states. This exchange hierarchy provides the microscopic basis for understanding the magnetic origin of the magnetoelectric behavior of \cco.

\section{Magnetic exchange interactions and their microscopic origin}
\label{sec:Heisenberg_Hamiltonian}

\subsection{Heisenberg Hamiltonian and microscopic exchange pathways}

We describe the magnetic interactions using an isotropic Heisenberg Hamiltonian that includes pairwise exchange interactions between all magnetic sites, without restricting their spatial range:
\begin{eqnarray}
H & = & \sum_{<i,j>} \jbbm \, {\bm{S}}^{\mathrm{Cr}}_{i} \cdot {\bm{S}}^{\mathrm{Cr}}_{j} + \sum_{<i,j>} \jabm \, {\bm{S}}^{\mathrm{Co}}_{i} \cdot {\bm{S}}^{\mathrm{Cr}}_{j} \nonumber \\ 
& & + \sum_{<i,j>} \jaam \, {\bm{S}}^{\mathrm{Co}}_{i} \cdot {\bm{S}}^{\mathrm{Co}}_{j} \, ,
\label{eq:heisenberg_hamiltonian_0}
\end{eqnarray}
where $i$ and $j$ label magnetic atomic sites, $J_{ij}$ denotes the isotropic exchange interaction between spins at sites $i$ and $j$, and ${\bm{S}}_i$ and ${\bm{S}}_j$ are the corresponding spin operators.
We adopt the convention that the spin operators are not normalized to unity, but instead satisfy $|\bm{S}_i| = |\bm{S}_j| = S$, where $S$ is the spin quantum number, and we use $S=3/2$ for both Co and Cr given three unpaired $3d$ electrons (Cr$^{3+}$ $d^3$, Co$^{2+}$ $d^7$ high spin).
The Hamiltonian in Eq.~\eqref{eq:heisenberg_hamiltonian_0} neglects additional magnetic interactions such as the Dzyaloshinskii–Moriya, single-ion anisotropy, and higher-order exchange terms, which we find are unnecessary to explain the neutron scattering data.
We adopt the convention that each pairwise exchange interaction is counted only once in the Heisenberg Hamiltonian (see Sec.~S1 of the Supplemental Material (SM)~\cite{SM}).

To gain microscopic insight into the origin and relative strengths of the exchange interactions, we first discuss a simplified orbital picture based on the geometry of the magnetic exchange pathways and the Goodenough--Kanamori rules. The first-nearest-neighbor interaction between Cr atoms occurs across a Cr--O--Cr bond angle of $\sim 95^\circ$, close to the $90^\circ$ geometry, where orbital overlap with the oxygen $2p$ states can occur through either $\pi$- or $\sigma$-bonding arrangements, in addition to direct Cr--Cr exchange \cite{Dwight:1968}:
\begin{align}
J_{\mathrm{Cr\text{--}Cr},1} = 2\alpha_{\sigma\pi}\left\{\sigma\pi\right\}^2 + 2\alpha_{\pi\pi}\left\{\pi\pi\right\}^2 + J_{\text{Cr--Cr},1}^\text{direct} \,,
\label{j1}
\end{align}
where $\left\{ nn' \right\}^2$ is the superexchange orbital overlap between neighboring orbital wavefunctions $n$ and $n'$ through an oxygen atom, and $\alpha_{nn'}$ is the amplitude whose sign and magnitude can be inferred from the Goodenough-Kanamori rules~\cite{Goodenough:1958, Kanamori:1959}.
The direct exchange arises from virtual electron hopping between neighboring Cr sites. 
In \cco, only the nearest-neighbor $J_{\mathrm{Cr\text{--}Cr},1}$ is expected to have a nonzero direct exchange, since the Co--Cr bond is too distant for direct wavefunction overlap \cite{Dwight:1968}.
Due to the three contributions in $J_{\mathrm{Cr\text{--}Cr},1}$, the overall sign, as well as the magnitude, are difficult to estimate from geometrical arguments alone \cite{Ederer:2007}.
In the case of Cr chalcogenide spinels with S or Se and nonmagnetic $A$ sites, the ferromagnetic (FM) ground states are dominated by a strong $\sigma\pi$ contribution to $J_{\mathrm{Cr\text{--}Cr},1}$, which is always FM \cite{Dwight:1968}.
However, since the precursor order in \cco is not FM but rather FiM, $J_{\mathrm{Cr\text{--}Cr},1}$ may be different for Cr oxides.
Additionally, distant-neighbor interactions such as $J_{\mathrm{Cr\text{--}Cr},2}$ may also be present if the oxygen wavefunctions are large enough to directly overlap with other oxygen (see Sec.~S2 and Figs.~S1 and S2 of the SM~\cite{SM}).

\subsection{First-principles calculations of magnetic exchange interactions}

To obtain the values for all the exchange parameters, we carried out a multi-pronged investigation using DFT+$U$ (see Sec.~S3 of the SM~\cite{SM}) with \textit{ab initio} Hubbard parameters (see Sec.~S4 of the SM~\cite{SM}).
We choose the FiM structure as the reference magnetic configuration (see Fig.~\ref{fig-DFT}), under the assumption that the tilting associated with the spiral does not qualitatively alter the exchange parameters nor introduce severe quantitative disagreement with experiment.
This assumption is reasonable considering that the $c$-axis component of the spins in the spiral ground state order are experimentally observed to be the same directions as in the FiM precursor phase \cite{Menyuk:1964}.
Within this framework, we first calculate the magnetic exchange interactions using the MFT method~\cite{Liechtenstein:1987, Katsnelson:2000, Szilva:2023} (see Sec.~S5 of the SM~\cite{SM}). An important advantage of MFT over the $\Delta E$ method (see Sec.~S6 of the SM~\cite{SM}) is that it provides an efficient means of evaluating exchange interactions across multiple coordination shells, allowing us to identify the spatial range of the relevant magnetic couplings and determine which interactions need to be considered in subsequent calculations.

\begin{figure*}[t]
\includegraphics[width=0.85\textwidth]{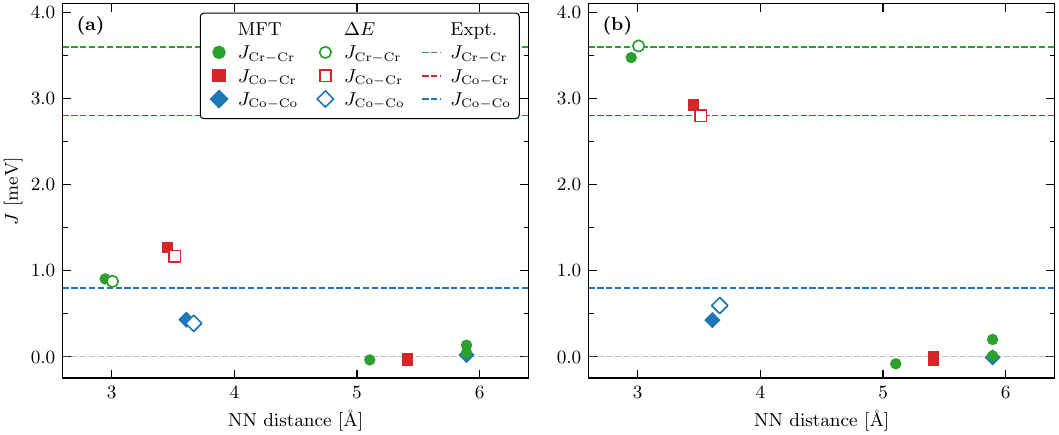}
\caption{
Comparison of theoretical and experimental magnetic exchange parameters as a function of the nearest-neighbor (NN) distance. (a) Exchange parameters calculated using the MFT (filled symbols) and $\Delta E$ (open symbols) methods within DFT+$U$ with the \textit{ab initio} Hubbard parameters. (b) Same as in (a), but using the empirically optimized Hubbard parameters. All Hubbard $U$ values are reported in Table~\ref{tab-uvpars}. The experimental exchange parameters are indicated by horizontal dashed lines. The numerical values of all calculated exchange parameters are listed in Table~S1 of the SM~\cite{SM}.
}
\label{J-theory}
\end{figure*}

Our MFT results, shown by the filled symbols in Fig.~\ref{J-theory}(a), were obtained on top of the DFT+$U$ with \textit{ab initio} $U$ parameters listed in Table~\ref{tab-uvpars}. They confirm that the three first-neighbor interactions—Cr--Cr, Co--Cr, and Co--Co—are the dominant exchange interactions (see Fig.~\ref{fig-DFT}). By contrast, the further-neighbor interactions up to 6~\AA{} are generally negligible, with most exchange parameters, including $J_{\mathrm{Cr\text{--}Cr},2}$, being close to zero. Additional results for more distant neighbors are listed in Sec.~S7 of the SM~\cite{SM}.
Interestingly, we do find a small but measurable difference between the two types of third-neighbor pathways contributing to $J_{\mathrm{Cr\text{--}Cr},3}$, arising from whether the two oxygen atoms along the pathway share a common Co neighbor (see Fig.~S3 of the SM~\cite{SM}) or not.
Such a difference between the two path types was predicted by Dwight and Menyuk \cite{Dwight:1968}, and is visible by the vertically offset symbols near 5.9~\ang in Fig.~\ref{J-theory}.
This finding gives us confidence that the exchange pathways are accurately captured by our MFT calculations.
The very small magnitude of all interactions beyond the first-neighbor shell, however, establishes that oxygen-oxygen orbital overlap is negligible in this system.
This general result is likely relevant for transition-metal spinel oxides beyond \cco, and provides an important simplification for our LSWT models that are fitted to the neutron scattering data.

Using the experimentally determined exchange parameters, $\{\jbbm,\jabm,\jaam\}=\{3.6,2.8,0.8\}$~meV (dashed horizontal lines in Fig.~\ref{J-theory}(a)), we find that the MFT results obtained on top of DFT+$U$ with the \textit{ab initio} Hubbard $U$ parameters systematically underestimate the exchange values. To establish whether this discrepancy originates from the MFT approach itself~\cite{dosSantos:2026}, we employ an independent method based on total-energy differences, $\Delta E$~\cite{Xiang:2011, Xiang:2013b, Sabani:2020}. The corresponding exchange parameters, shown as open symbols in Fig.~\ref{J-theory}(a), are in excellent agreement with those obtained using MFT. We note that the $\Delta E$ approach is used here to evaluate only the three nearest-neighbor exchange interactions, which are the dominant contributions and are the primary focus of our analysis. The close agreement between the two methods indicates that the discrepancy with experiment is not associated with the choice of method used to evaluate the exchange parameters. Rather, it points to a limitation in the underlying DFT+$U$ description, and in particular suggests that the \textit{ab initio} Hubbard parameters may not provide an optimal description of the magnetic interactions in this system.

\subsection{Optimization of Hubbard parameters against experiment}

To investigate this possibility, we perform a systematic scan of the Hubbard parameters for Co and Cr, $U_\mathrm{Co}$ and $U_\mathrm{Cr}$, seeking combinations that simultaneously reproduce the three experimental exchange parameters. For computational convenience, the scan is performed using the $\Delta E$ approach; however, the close agreement between MFT and $\Delta E$ established above indicates that the same optimization could be carried out using MFT, as we verify \textit{a posteriori} below. The results are presented in Fig.~\ref{J-heuristic-scan}, where the surfaces represent the calculated exchange parameters as functions of $U_\mathrm{Co}$ and $U_\mathrm{Cr}$. The purple stars mark the results obtained using the \textit{ab initio} Hubbard parameters, while the red curves indicate the parameter combinations that reproduce the corresponding experimental exchange values. As expected, each experimental exchange parameter can be reproduced by multiple combinations of $U_\mathrm{Co}$ and $U_\mathrm{Cr}$ considered separately. The simultaneous reproduction of all three exchange parameters, however, provides a more stringent constraint on the choice of Hubbard parameters. We find that the combination of empirical $U_\mathrm{Co}=4.3$~eV and $U_\mathrm{Cr}=2.0$~eV yields the best overall agreement with experiment, minimizing the deviation of the three calculated exchange parameters from their experimental values. The resulting exchange parameters are in remarkable agreement with experiment, as shown by the open symbols in Fig.~\ref{J-theory}(b). Compared with the \textit{ab initio} Hubbard parameters [Fig.~\ref{J-theory}(a)], the empirical ones enhance \jbb by a factor of about 4 (from 0.87 to 3.61~meV with $\Delta E$) and \jab by a factor of about 2.4 (from 1.16 to 2.80~meV), whereas \jaa changes only moderately (from 0.39 to 0.59~meV). As an additional consistency check, we recalculate the exchange parameters using MFT with these empirical Hubbard parameters. The MFT results, represented by filled symbols in Fig.~\ref{J-theory}(b), are again in close agreement with those obtained using $\Delta E$ and reproduce the experimental first-neighbor exchange parameters well. Interestingly, the empirical Hubbard parameters enhance not only the three dominant first-neighbor interactions but also the third-neighbor Cr--Cr interaction, $J_{\mathrm{Cr\text{--}Cr},3}$. In particular, the difference between the two third-neighbor exchange pathways becomes more pronounced, indicating an enhanced sensitivity of these interactions to the choice of Hubbard parameters. Thus, while the empirical adjustment primarily improves the quantitative description of the dominant magnetic interactions, it also modifies the magnitude and relative strength of selected further-neighbor interactions. We nevertheless retain our original Heisenberg Hamiltonian, neglecting $J_{\mathrm{Cr\text{--}Cr},3}$, since this interaction remains substantially weaker than the three dominant nearest-neighbor interactions.

\subsection{Consistency with the electronic structure}

\begin{figure}[t]
\includegraphics[width=0.45\textwidth]{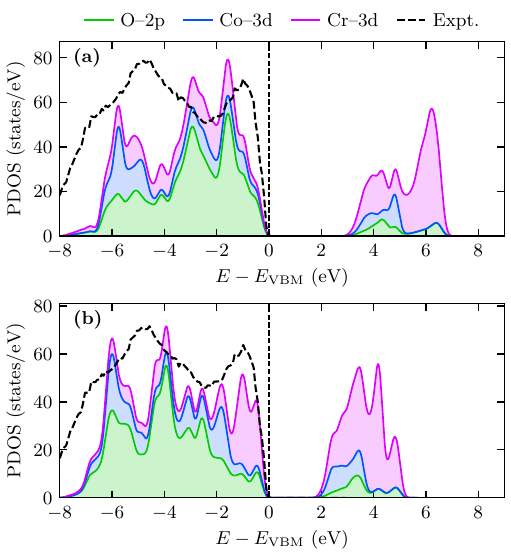}
\caption{(a) PDOS calculated using DFT+$U$ with the \textit{ab initio} Hubbard parameters. (b) Same as in (a), but using the empirically optimized Hubbard parameters. In both panels, the PDOS is obtained by summing the contributions from the spin-up and spin-down channels. All Hubbard $U$ values are reported in Table~\ref{tab-uvpars}. The experimental XPS data are taken from Ref.~\cite{Mohanty:2020}.}
\label{pdos_combined}
\end{figure}

Interestingly, the empirically determined Hubbard parameters also improve the description of other physical properties of \cco. Figure~\ref{pdos_combined} compares the calculated projected density of states (PDOS) obtained using the \textit{ab initio} and empirical Hubbard $U$ parameters with the experimental X-ray photoelectron spectroscopy (XPS) data from Ref.~\cite{Mohanty:2020}, shown as a black dashed line. The PDOS calculated using the empirical parameters exhibits better agreement with the experimental spectrum, particularly in the energy range immediately below the valence band maximum (VBM), $-2 < E-E_\mathrm{VBM} < 0$~eV. Furthermore, the band gap obtained with the empirical parameters (2.0~eV) is considerably closer to the experimental value of 1.65~eV~\cite{Benrighi:2021} (measured on nanoparticles) than that obtained with the \textit{ab initio} parameters (3.2~eV).

Taken together, these results indicate that the empirically determined Hubbard parameters provide a more consistent description of the magnetic interactions and electronic structure of \cco than the \textit{ab initio} parameters considered here. We therefore adopt the empirical $U_\mathrm{Co}$ and $U_\mathrm{Cr}$ parameters as the reference values for the analysis and interpretation of the experimental results. More generally, our results demonstrate the effectiveness of combining MFT, which provides access to a broader set of exchange interactions, with the $\Delta E$ approach, which is convenient for systematically identifying Hubbard parameters that reproduce experimentally determined magnetic exchange interactions.

\begin{figure}[t]
\includegraphics[width=0.4\textwidth]{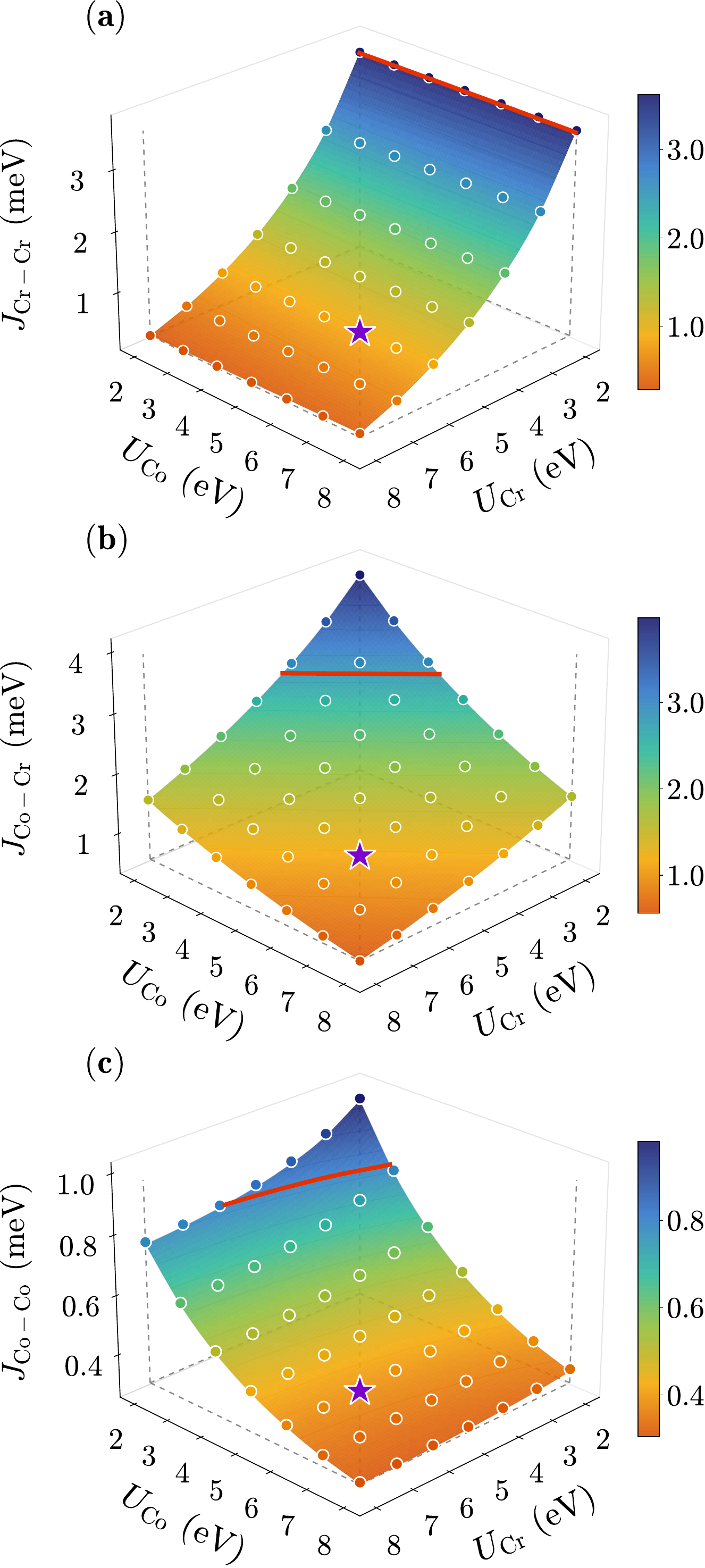}
\caption{DFT+$U$ scan of the magnetic exchange parameters (a) \jbb, (b) \jab, and (c) \jaa as functions of $U_\mathrm{Co}$ and $U_\mathrm{Cr}$, evaluated using the $\Delta E$ method. The optimal simultaneous agreement with the three experimental exchange parameters is obtained for the empirical Hubbard $U$ values reported in Table~\ref{tab-uvpars}. The purple star marks the exchange parameters calculated using DFT+$U$ with \textit{ab initio} Hubbard $U$ values, while the red solid lines indicate the parameter combinations that reproduce the corresponding experimental exchange values.}
\label{J-heuristic-scan}
\end{figure}

\section{Inelastic neutron scattering: spin-wave excitations and frustrated magnetic interactions}
\label{sec:INS}

The theoretical analysis presented in Sec.~\ref{sec:Heisenberg_Hamiltonian} identified three dominant nearest-neighbor exchange interactions, Cr--Cr, Co--Cr, and Co--Co, and showed that the further-neighbor interactions are generally negligible. We now examine how this minimal Heisenberg model describes the experimentally observed magnetic excitations. In particular, we compare the INS measurements with LSWT calculations based on the exchange parameters determined in the preceding section.

\subsection{Spin-wave dispersions and comparison with LSWT}

Inelastic neutron scattering (INS) experiments were carried out at the spectrometers MERLIN (ISIS, UK) and CAMEA (SINQ, PSI). To model the observed spin wave dispersion observed at MERLIN, we employed linear spin wave theory (LSWT) using the software SpinW in Matlab \cite{Toth:2015} with a magnetic supercell of $3 \times 3 \times 1$, which implies a propagation wavevector of $Q= (0.67,0.67,0)$ that is close to the real wavevector $Q= (0.63,0.63,0)$.
Using a set of trial models spanning the range of reasonable exchange parameters, the magnetic ground state was determined for each model using the \textit{optmagsteep} quench method implemented in SpinW.
All other technical details of the experimental methods and LSWT calculations are provided in Appendix~\ref{sec:expt_details}.

\begin{figure}[t]
\includegraphics[width=0.45\textwidth]{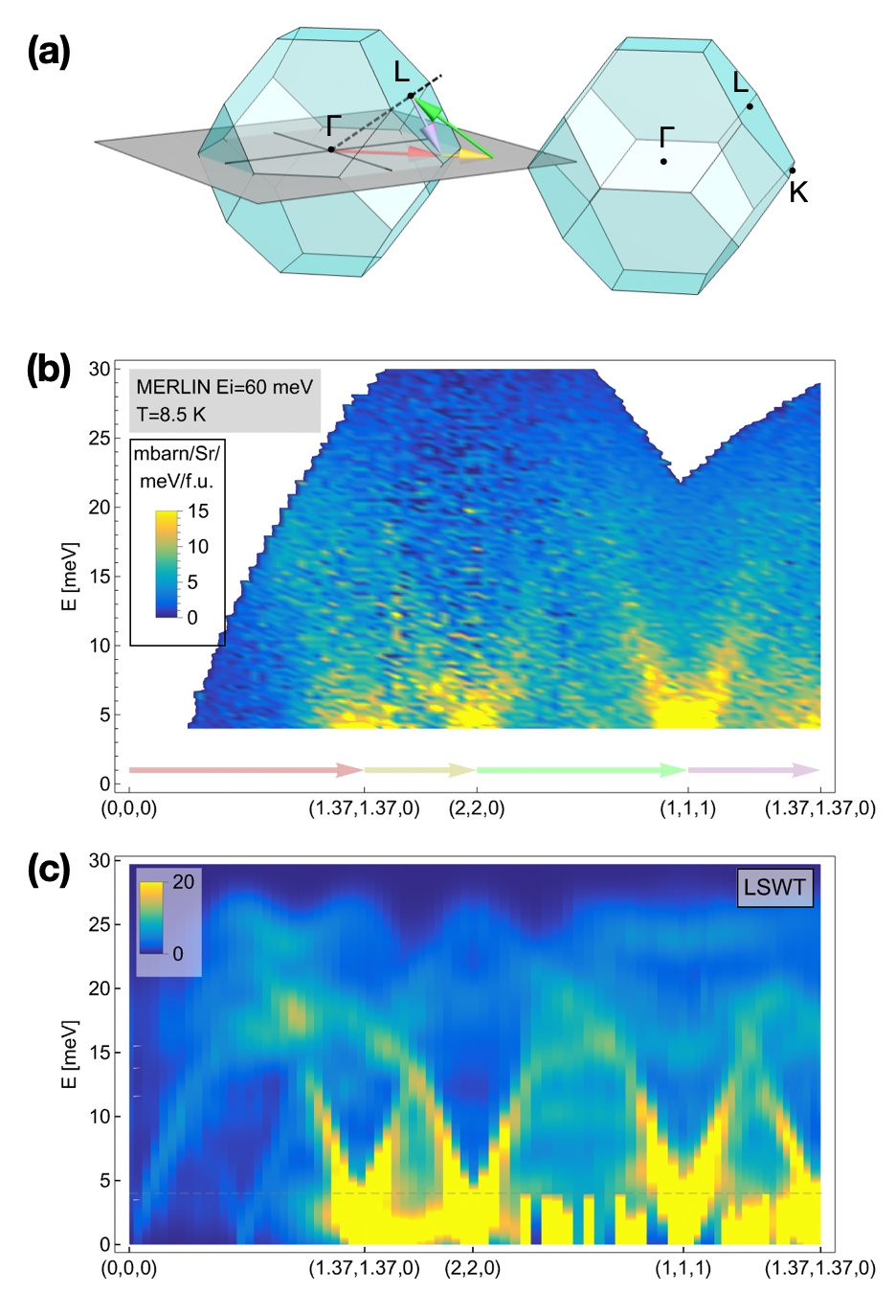}
\caption{
Spin-wave dispersion measured at MERLIN and compared with LSWT.
(a)~Reciprocal-space trajectory of the dispersion measurements, shown relative to the first Brillouin zone and passing through the $(000)$ and $(220)$ zone centers.
(b)~INS intensity measured at MERLIN and normalized to absolute intensity units. Upward-dispersing spin-wave cones emerge from the strong incommensurate magnetic reflection at $(220)-\delta \approx (1.37,1.37,0)$, as well as from the $(220)$ and $(111)$ zone centers. The total magnetic bandwidth is approximately 25~meV.
(c)~Calculated spin-wave dispersion obtained using the LSWT model, with the best-fit exchange parameters $\{ \jbbm,\jabm,\jaam \} = \{3.6,2.8,0.8\}$~meV. The dashed horizontal line indicates the energy cutoff below which the MERLIN data are affected by elastic scattering and have therefore been excluded from panel (b).}
\label{fig-Dispersion}
\end{figure}

We begin by considering the best-fit values of the three nearest-neighbor exchange interactions, $\{ \jbbm,\jabm,\jaam \} = \{3.6,2.8,0.8\}$~meV, and their agreement with the INS data (see Sec.~S1 of the SM~\cite{SM}). Figure~\ref{fig-Dispersion}(a) shows a path through the reciprocal lattice of the fcc structure, passing through the spiral magnetic satellite with the largest magnetic structure factor, $(220)-\delta$, where $\delta=(0.63,0.63,0)$, as well as the $(200)$ and $(111)$ Brillouin zone centers.
Figure~\ref{fig-Dispersion}(b) shows the INS intensity measured at MERLIN along this path, using an incident neutron energy of $E_i=60$~meV. The data are normalized to absolute intensity units using an independent measurement of a vanadium standard. Well-defined spin-wave cones emerge from all the high-symmetry positions, including the commensurate Brillouin zone centers and the incommensurate magnetic satellite, with similar scattering intensities at both the commensurate and incommensurate positions.

The corresponding LSWT calculation, based on the three exchange interactions introduced above and theoretically analyzed in Sec.~\ref{sec:Heisenberg_Hamiltonian}, is shown in Fig.~\ref{fig-Dispersion}(c). The calculated spectrum agrees remarkably well with the experimental data in terms of the overall magnetic bandwidth, dispersion characteristics, and absolute intensities. This agreement demonstrates that the three dominant nearest-neighbor interactions identified by our first-principles calculations provide a good description of the experimentally observed spin-wave excitations.

To further investigate the INS data and compare them with the LSWT calculations over a broader region of reciprocal space, we consider two complementary scattering planes, $HK0$ and $HHL$, whose orientations are illustrated in Fig.~\ref{fig-INS}(a). Measurements in both orientations reveal additional features of the magnetic excitation spectrum, including an extended distribution of scattering near the Brillouin zone boundary.
The presence of such a distribution is atypical for ordered magnets and invites a deeper look into the origin of fluctuations with a significant distribution of wavevectors.

\subsection{Spin liquid-like magnetic scattering near the Brillouin zone boundary}

\begin{figure*}[t]
\includegraphics[width=0.9\textwidth]{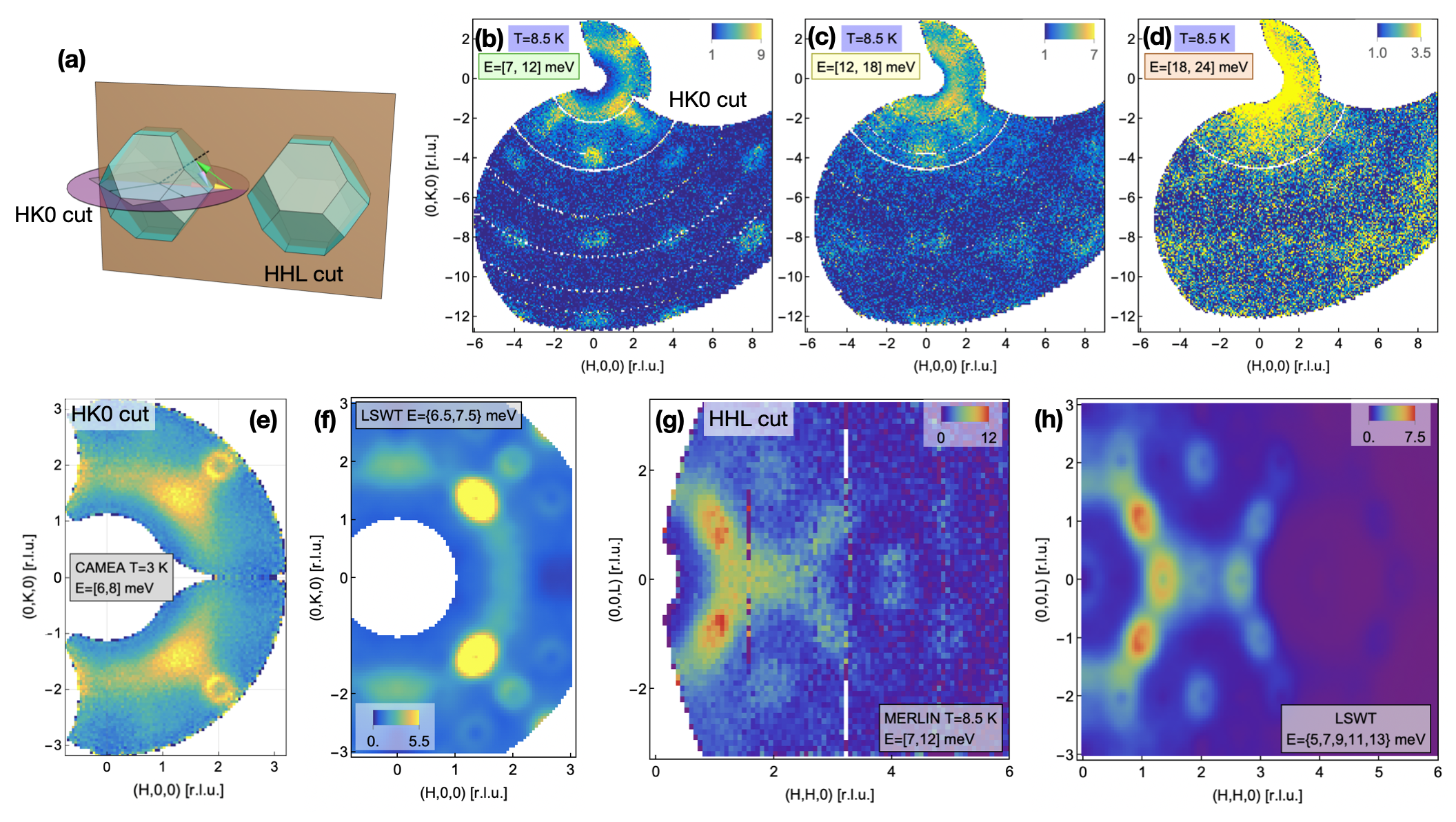}
\caption{
(a) Positions of the two cut directions, $HK0$ and $HHL$, relative to the two Brillouin zones and the dispersion trajectory shown in Fig.~\ref{fig-Dispersion}.
(b--d) Constant-energy $HK0$ cuts of the MERLIN data at three energies. The relatively strong intensity at low $Q$ indicates that magnetic scattering dominates in this region, whereas phonon contributions become increasingly significant beyond approximately 8~r.l.u. (6.03~\AA$^{-1}$).
(e) $HK0$ cut of the CAMEA data measured at $T=3$~K, and (f) the corresponding LSWT result.
(g) $HHL$ cut of the MERLIN data measured at $T=8.5$~K, and (h) the corresponding LSWT result.
}
\label{fig-INS}
\end{figure*}

Figures~\ref{fig-INS}(b--d) show the energy dependence of the scattering in the $HK0$ plane over an extended range of momentum transfer $Q$. The features observed at low $Q$ are predominantly magnetic rather than phononic, as their intensity decreases substantially across successive Brillouin zones, following the expected decay of the magnetic form factor. By contrast, phonon scattering becomes increasingly important at higher momentum transfers. Indeed, a slight enhancement of the scattering intensity at some high-$Q$ zone centers, particularly visible in Fig.~\ref{fig-INS}(d), indicates where the phonon contribution becomes significant. These observations establish the magnetic origin of the low-$Q$ scattering and demonstrate the need to account for it using a magnetic Hamiltonian.

Figures~\ref{fig-INS}(e) and \ref{fig-INS}(f) show a constant-energy slice between 6 and 8~meV in the $HK0$ plane, obtained from the CAMEA data, together with the corresponding LSWT calculation. Excellent agreement is observed between experiment and theory for the dispersive features around $(220)$, which are sharply defined and indicate steep spin-wave cones associated with the FiM order, whose propagation wavevector is $q=(0,0,0)$. In addition to these well-defined excitations, the experimental data reveal a broad, ring-like distribution of scattering intensity with an approximately constant magnitude of $|Q|$ within the $HK0$ plane. As can be seen from the reciprocal-space sketch in Fig.~\ref{fig-INS}(a), this feature lies close to the Brillouin zone boundary. The intensity along the ring is not uniform, with a pronounced maximum along the [110] direction. Interestingly, this maximum coincides precisely with the position of the strongest incommensurate magnetic reflection associated with the spiral magnetic order, $Q=(1.37,1.37,0)$.

The origin of this ring-like scattering becomes more apparent when considering the complementary measurements in the high-symmetry $HHL$ plane. Figures~\ref{fig-INS}(g) and \ref{fig-INS}(h) compare the MERLIN data in the energy-transfer range of 7--12~meV with the corresponding LSWT calculations. In this plane, the broad manifold of scattering follows the contours of the Brillouin zone boundary. Additional dispersive cones are also visible around $(220)$, $(111)$, $(11\bar{1})$, and the incommensurate magnetic satellite $(220)-\delta=(1.37,1.37,0)$.

This extended distribution of magnetic intensity resembles the scattering previously reported in materials hosting a ``spiral spin liquid''. This comparison is particularly relevant because the Co sublattice in \cco forms a diamond lattice. In the spinel MnSc$_2$S$_4$, for example, the diamond-lattice Mn sublattice was proposed to host a ``spiral surface'', consisting of a manifold of nearly degenerate magnetic states near the Brillouin zone boundary \cite{Gao:2017, Bergman:2007}. More generally, spiral spin-liquid behavior can be associated with manifolds of nearly degenerate states located at different positions in reciprocal space, depending on the degree of magnetic frustration. Examples include FeCl$_3$ \cite{Gao:2022a} and AgCrSe$_2$ \cite{Andriushin:2025}, where the corresponding manifolds are located closer to the Brillouin zone center, and MnSc$_2$S$_4$, where the manifold occurs near the zone boundary as a consequence of stronger geometric frustration. Importantly, entropy has been proposed to play a role in stabilizing the actual magnetic ground state from within the manifold of nearly degenerate configurations in these materials \cite{Bergman:2007}.

\subsection{Microscopic origin of the spin liquid-like manifold}

The comparison with spiral spin-liquid materials raises the question of the microscopic origin of the extended scattering manifold in \cco. For the diamond lattice, it has been argued that second-neighbor interactions are necessary to generate the degenerate spiral surface through magnetic frustration \cite{Gao:2017, Bergman:2007}. However, as demonstrated by our MFT calculations in Sec.~\ref{sec:Heisenberg_Hamiltonian}, the second-neighbor Co--Co interaction in \cco is negligible (see Fig.~\ref{J-theory}(b)). Therefore, the conventional frustration mechanism involving significant further-neighbor interactions is not available in this system.

Instead, frustration associated with the Cr--Cr and Co--Cr exchange interactions may provide the key to understanding the extended manifold observed experimentally. In particular, our theoretical analysis reveals that \jbb $\approx$ \jab, meaning that the Cr--Cr and Co--Cr exchange interactions have comparable strengths. This near equality gives rise to a large number of frustrated spin configurations with nearly the same energy. From energetic considerations, the main constraint on these configurations is that they propagate with a wavevector near the Brillouin zone boundary, such that the average magnetization within a unit cell remains largely compensated, i.e., antiferromagnetic. In this way, both the dominant Cr--Cr and Co--Cr exchange interactions can remain satisfied for a large number of different magnetic configurations.
Such a frustration mechanism provides a natural explanation for the extended manifold of scattering observed near the Brillouin zone boundary in \cco, while differing from the mechanism proposed for previously studied spiral spin-liquid materials. Rather than relying on competing first- and second-neighbor interactions on the diamond lattice, the near equality of the dominant Cr--Cr and Co--Cr interactions allows a large number of nearly degenerate configurations to emerge from the nearest-neighbor exchange network itself.

Overall, our LSWT model, which includes only the three dominant nearest-neighbor exchange interactions, captures the principal features observed in the INS data, as shown in Figs.~\ref{fig-Dispersion} and \ref{fig-INS}. Furthermore, the comparable strengths of the Cr--Cr and Co--Cr interactions provide a possible microscopic explanation for the extended manifold of spin liquid-like magnetic scattering near the Brillouin zone boundary.

\section{Magnetic ground-state phase diagram and the role of individual exchange interactions}
\label{sec:phase_diagram}

\subsection{Three-dimensional phase diagram}

To elucidate the role of the different exchange interactions in determining the magnetic ground state, we construct a magnetic ground-state phase diagram. This provides a systematic way to explore how the different exchange interactions influence the magnetic ordering and to identify the parameter region compatible with the experimentally observed spin structure. It also allows us to assess the sensitivity of the magnetic ground state to variations in the exchange parameters. Since the DFT+$U$ calculations indicate that only three exchange interactions between neighboring magnetic ions are relevant, the phase diagram can be conveniently represented in a three-dimensional parameter space spanned by $\jbbm$, $\jabm$, and $\jaam$. Here, positive and negative exchange parameters correspond to AF and FM interactions, respectively, according to our convention, Eq.~\eqref{eq:heisenberg_hamiltonian_0}.

\begin{figure*}[t]
\includegraphics[width=0.8\textwidth]{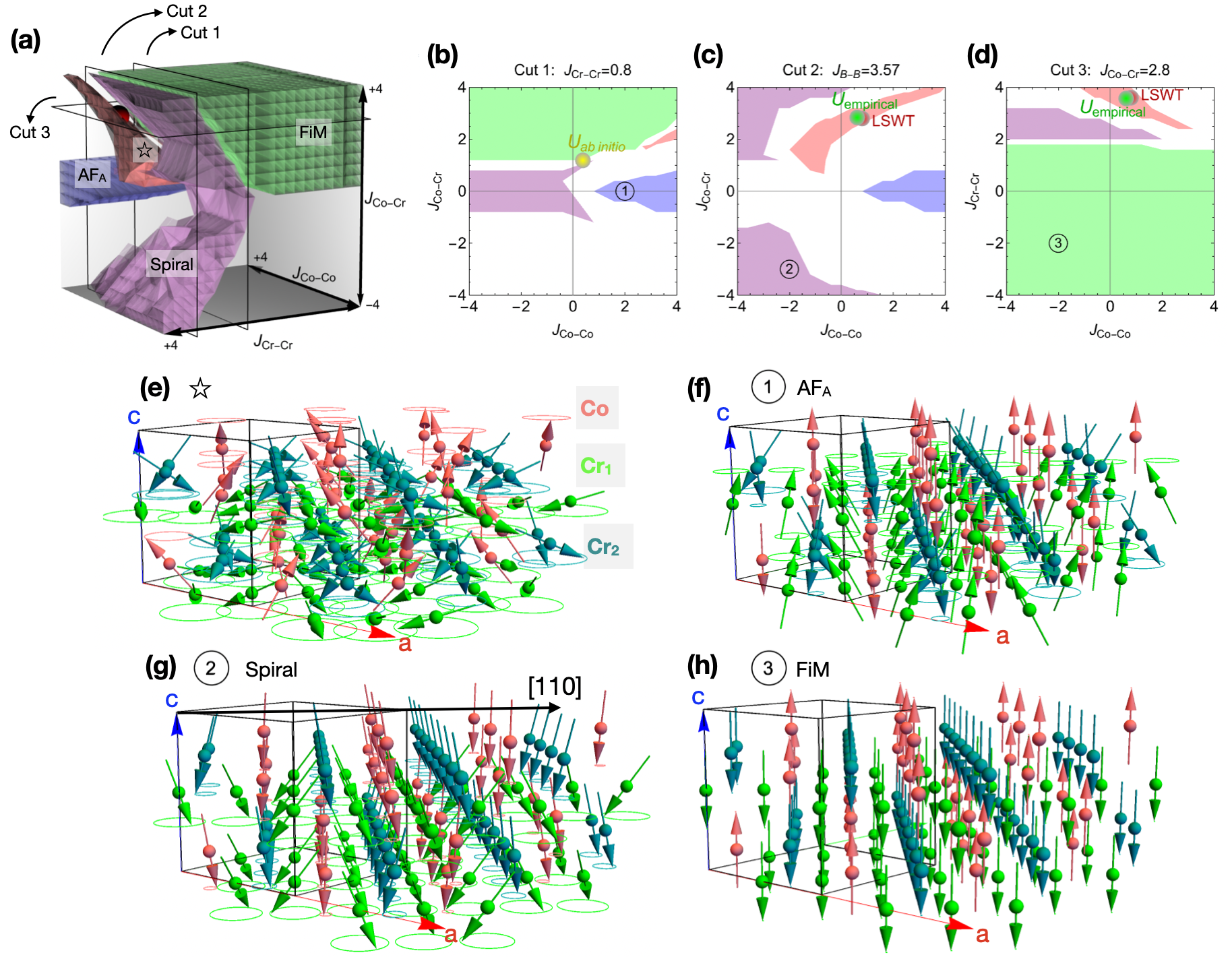}
\caption{
Magnetic ground-state phase diagram obtained using the SpinW quench method, starting from the experimentally observed spiral structure.
(a) Phase diagram in the three-dimensional parameter space spanned by $\jbbm$, $\jabm$, and $\jaam$, with all other exchange parameters set to zero. The corresponding phase diagram including $J_{\mathrm{Cr\text{--}Cr},3}=0.2$~meV is shown in Sec.~S8 of the SM~\cite{SM}. The definitions of the four regions are given in Table~\ref{tab-pddefs}.
(b--d) Two-dimensional cuts through the phase diagram along the directions indicated in (a). The yellow and green spheres indicate the DFT+$U$ solutions obtained using the \textit{ab initio} and empirical Hubbard $U$ parameters, respectively, while the red sphere indicates the exchange parameters obtained from the experimental LSWT analysis. The numbered circles indicate representative exchange parameter sets, whose corresponding relaxed spin structures are shown below.
(e) Relaxed spin structure obtained using the exchange parameters identified from the experimental LSWT analysis, showing Co apical opening angles close to the experimentally observed value \cite{Menyuk:1964}.
(f--h) Relaxed spin structures corresponding to the numbered parameter sets in (b--d), illustrating the characteristic magnetic configurations in the different regions of the phase diagram.
}
\label{fig-PhaseDiag}
\end{figure*}

Figure~\ref{fig-PhaseDiag}(a) shows the resulting phase diagram, which can be divided into several regions characterized by qualitatively distinct magnetic structures. We classify these solutions according to the criteria summarized in Table~\ref{tab-pddefs}. The FiM region, shown in green, occurs for $\jbbm<0$ (FM) and $\jabm>0$ (AF). In this configuration, the four Cr sublattices are mutually FM-coupled and aligned opposite to the two mutually FM-coupled Co sublattices. A fully FM solution exists in a region of identical shape, obtained by reflection across the plane $\jabm=0$, but is omitted from Fig.~\ref{fig-PhaseDiag}(a) for clarity.
The dark-blue region, labeled AF$_\mathrm{A}$, comprises solutions in which the two Co sublattices are oppositely aligned, corresponding to AF coupling between them. This region occurs primarily toward the back-left side of the phase diagram, where $\jaam>0$. The purple region comprises spiral-like solutions, identified by a strong correlation between the azimuthal spin angle and the atomic position along the [110] direction. In other words, the spin orientations exhibit an approximately systematic rotation as one moves along this direction, as expected for a spin spiral.

\begin{table}[t]
\centering
\begin{tabular}{c|c}
\hline\hline
Label & Definition \\
\hline\hline
FiM  &   Ferrimagnetic, four FM Cr sublattices \\ & opposite to two FM Co sublattices   \\
\hline
AF$_\mathrm{A}$  &  Opposite FM directions for the \\ & two Co sublattices   \\
\hline
$\star$  &  Spiral solutions with Co and Cr sublattices in \\ & opposite directions, and Co apical angle $>15{}^\circ$  \\
\hline
Spiral  &   Spiral solutions with the highest correlation \\ & between angle and position along [110] \\
\hline\hline
\end{tabular}
\caption{Operational criteria used to classify the relaxed magnetic structures in the phase diagram of Fig.~\ref{fig-PhaseDiag}. The $\star$ region is a subset of the spiral region satisfying additional criteria based on the experimentally observed magnetic structure.}
\label{tab-pddefs}
\end{table}

Of particular interest is the subset of this spiral region that is compatible with the experimentally observed magnetic structure of \cco, indicated in red and labeled $\star$. To identify this subset, we impose additional criteria based on the experimental structure reported in Ref.~\cite{Menyuk:1964}: the two Co sublattices must be mutually FM-coupled, the spin arrangement must be close to a well-defined spiral, and the apical opening angle of the Co spin cones must be close to the experimentally reported value of $30^\circ$ (see Fig.~S5 of the SM~\cite{SM}). Thus, the $\star$ region identifies solutions that reproduce the essential features of the experimental magnetic structure, rather than all possible spiral-like solutions.
The $\star$ region forms a narrow trajectory within the positive octant of the parameter space, where all three exchange interactions are AF. We can therefore use the spin-wave dispersion to further constrain the exchange parameters within this experimentally compatible region. By comparing the calculated spin-wave energies with the INS data (see Sec.~S9 and Figs.~S6 and S7 of the SM~\cite{SM}), we identify the parameter set $\{\jbbm,\jabm,\jaam\}=\{3.6,2.8,0.8\}$~meV as providing the best agreement with experiment. This solution is indicated by the red sphere in Fig.~\ref{fig-PhaseDiag}(a), and its corresponding relaxed spin structure is shown in Fig.~\ref{fig-PhaseDiag}(e).

To assess whether the three-dimensional parameter space provides an adequate description of the magnetic ground state, we also calculated the phase diagram including the additional interaction $J_{\mathrm{Cr\text{--}Cr},3}\approx0.2$~meV, as predicted by the MFT calculations [see Fig.~\ref{J-theory}(b)]. Although this interaction modifies the boundaries of the broader spiral region to some extent, the $\star$ region, identified primarily by the Co apical opening angle, remains almost unchanged. This weak sensitivity indicates that our LSWT solution is robust with respect to the inclusion of this additional exchange interaction.

\subsection{Influence of exchange interactions on the magnetic ground state}

In order to gain further insight into the role of each exchange interaction in stabilizing the different magnetic structures, we now examine selected two-dimensional cuts through the phase diagram. Figures~\ref{fig-PhaseDiag}(b--d) show three such cuts through the three-dimensional parameter space in Fig.~\ref{fig-PhaseDiag}(a). Figures~\ref{fig-PhaseDiag}(b) and (c) show two parallel cuts in the $\jabm$--$\jaam$ plane, with $\jbbm=0.8$ and 3.6~meV, respectively. Figure~\ref{fig-PhaseDiag}(d), in turn, shows a cut in the $\jbbm$--$\jaam$ plane at fixed $\jabm=2.8$~meV. The different regions are indicated using the same color scheme as in Fig.~\ref{fig-PhaseDiag}(a).
We also indicate the exchange parameters obtained from the experimental LSWT analysis (red sphere), as well as those obtained from DFT+$U$ using the \textit{ab initio} Hubbard $U$ parameters (yellow sphere) and the empirical Hubbard parameters $U_{\mathrm{Co}}=4.3$~eV and $U_{\mathrm{Cr}}=2.0$~eV (green sphere). The comparison highlights the importance of the Hubbard parameters in determining the magnetic ground state: the exchange parameters obtained using the \textit{ab initio} Hubbard $U$ values place the system outside the $\star$ region, whereas the empirically optimized Hubbard parameters yield a solution closer to the experimentally compatible magnetic structure. Note also that Fig.~\ref{fig-PhaseDiag}(d) illustrates the important role of $\jbbm$ in driving transitions between the FiM, spiral, and $\star$ regions.

To illustrate the magnetic structures associated with the different regions, we mark three representative parameter sets with numbered circles in Figs.~\ref{fig-PhaseDiag}(b--d). The corresponding spin configurations are shown in Figs.~\ref{fig-PhaseDiag}(f--h). In these representations, the circles indicate the rims of the cones traced by the spin vectors, making the orientations of the spins and their out-of-plane components apparent.
Structure 1, shown in Fig.~\ref{fig-PhaseDiag}(f), belongs to the dark-blue AF$_\mathrm{A}$ region. It is characterized by antiparallel alignment of the two Co sublattices, as indicated by the opposite spin directions on the red Co atoms. Structure 2, shown in Fig.~\ref{fig-PhaseDiag}(g), belongs to the purple spiral region and exhibits a clear spiral modulation propagating along the [110] direction, while the spin arrangement remains approximately uniform in the directions perpendicular to the propagation direction. Structure 3, shown in Fig.~\ref{fig-PhaseDiag}(h), belongs to the FiM region, where all Cr moments are aligned opposite to all Co moments.

An additional feature of the spiral region is its approximate symmetry with respect to the plane $\jabm=0$. This can be understood by examining the out-of-plane ($c$-axis) components of the magnetic moments. For the representative solution 2 with $\jabm<0$, the $c$-axis components of all magnetic sublattices point in the same direction, indicating FM alignment of these components. In contrast, for $\jabm>0$, particularly close to the $\star$ region, the Co and Cr sublattices have oppositely oriented $c$-axis components. This latter configuration is consistent with the experimentally observed structure of \cco.

Within the $\star$ region, the Co apical opening angle approaches the experimentally observed value of approximately $30^\circ$. These observations provide a physical picture of how the individual exchange interactions contribute to the magnetic structure. In particular, a positive (AF) $\jaam$ tends to tilt the Co moments away from one another while allowing their $c$-axis components to remain mutually FM-aligned and oppositely oriented with respect to the Cr moments. A similar tendency can arise in the Cr sublattices due to the relatively large positive $\jbbm$, which promotes substantial mutual tilting of the Cr moments while their $c$-axis components remain aligned in the same direction. The experimentally compatible spiral structure therefore requires the combined effect of all three AF interactions. This explains why the $\star$ region is confined to a narrow, approximately one-dimensional trajectory within the positive octant of the phase diagram.

\subsection{Comparison with classical stability criteria}

We can further compare the phase boundaries obtained from our numerical minimization with the classical stability criteria derived by Lyons \textit{et al.}~\cite{Lyons:1962}. For the ratio $\jbbm/\jabm$, the classical analysis predicts a FiM ground state for $u<8/9$. For our spin values, $S_{\mathrm{Co}}=S_{\mathrm{Cr}}=3/2$, this condition translates into $\jbbm/\jabm<2/3$, in excellent agreement with the corresponding boundary in our phase diagram. Notably, this boundary depends only weakly on \jaa. Similarly, the boundary between the spiral region and the region of non-spiral-like solutions lies approximately along the diagonal $\jbbm/\jabm\approx1$ in Fig.~\ref{fig-PhaseDiag}(a). This is close to the classical stability threshold of $\jbbm/\jabm=0.974$, corresponding to $u>1.298$ in Ref.~\cite{Lyons:1962}. The agreement between these classical stability criteria and our numerical phase boundaries supports the use of the SpinW quench method to identify candidate magnetic ground states for a given set of exchange parameters.

It is worth noting, however, that the relaxed spin structure shown in Fig.~\ref{fig-PhaseDiag}(e) does not exhibit perfectly uniform spiral planes, in contrast to the more regular spiral structure in Fig.~\ref{fig-PhaseDiag}(g). This difference reflects the fact that the quench method performs an unconstrained energy minimization and does not impose an ideal spiral geometry. Nevertheless, the resulting spin configurations reproduce the essential qualitative features of the different magnetic regions and provide a reliable basis for identifying the experimentally compatible ground state.

\section{Low-energy magnetic excitations and the selection of the spiral ground state}

\subsection{Low-energy magnetic excitations across the ordering transitions}

Having established a unique LSWT model that describes our neutron-scattering data, we now examine the formation of the magnetic ground state and its relationship to the precursor FiM phase. According to the neutron-diffraction measurements of Ref.~\cite{Menyuk:1964}, the $c$-axis components of the Co and Cr moments in the low-temperature spiral phase point in opposite directions, indicating AF alignment between the two sublattices. However, our LSWT analysis identifies \jbb as the largest exchange interaction, which also favors AF alignment, in this case between the Cr sublattices. This raises the question of whether entropic effects associated with the precursor FiM phase could contribute to stabilizing the spiral order, as has been proposed for \tbmno. If so, the observed spiral structure might not correspond to the ground state of the magnetic Hamiltonian described by our LSWT model.

\begin{figure*}[t]
\includegraphics[width=0.9\textwidth]{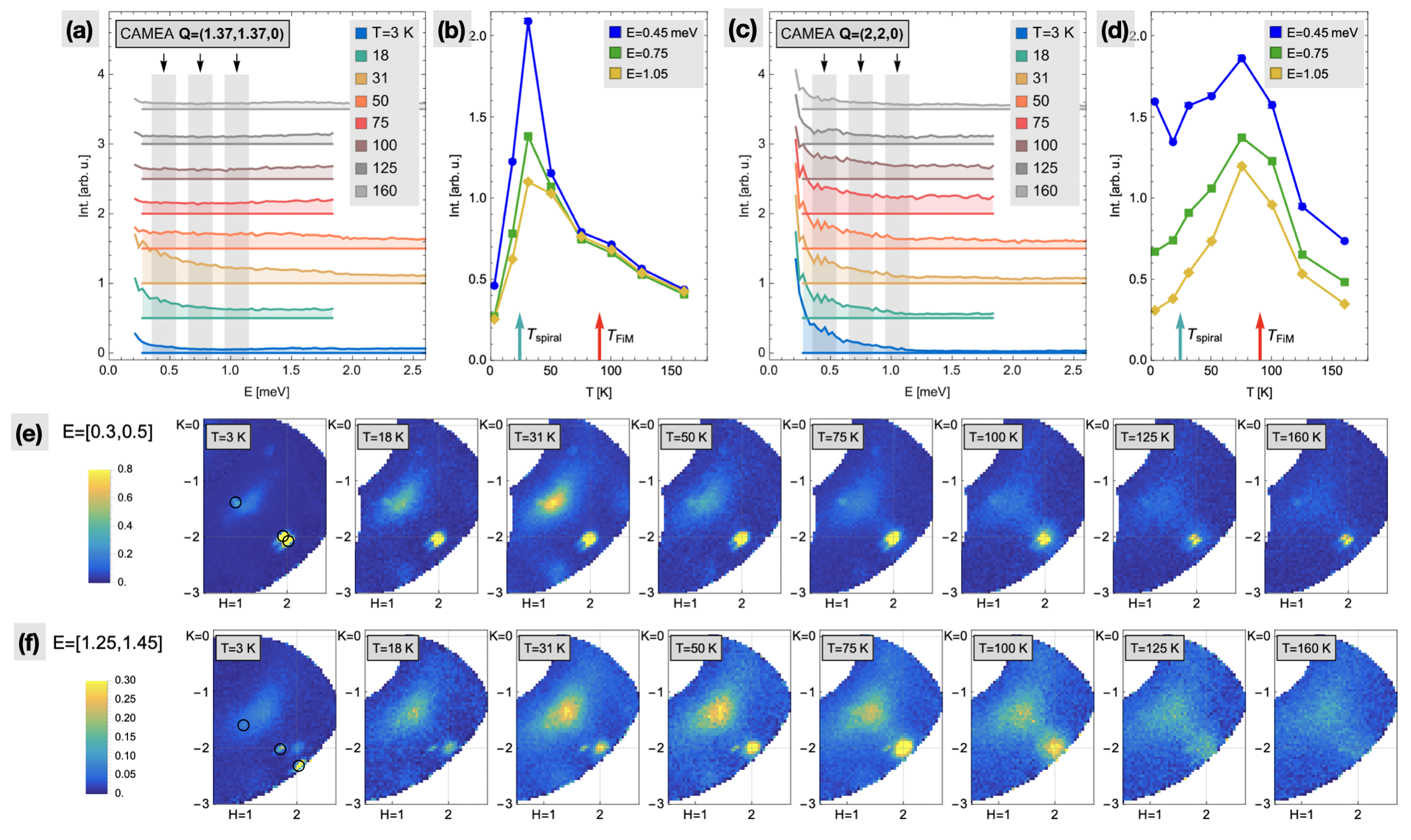}
\caption{
Low-energy neutron-scattering intensity around the nuclear Bragg reflection $(220)$ and the incommensurate spiral-order satellite $(220)-\delta$, measured using CAMEA.
(a) Energy scans at fixed $\mathbf{Q}=(220)-\delta$ for a range of temperatures, and (b) integrated intensities over the three energy intervals indicated by the gray rectangles in (a).
(c,d) Corresponding measurements at $\mathbf{Q}=(220)$. The low-energy intensity at the satellite position is largest near the spiral ordering temperature $T_s=25$~K, whereas that at the commensurate position is largest near the FiM ordering temperature $T_C=90$~K.
(e) Constant-energy maps integrated over $E=0.3$--$0.5$~meV, showing the reciprocal-space distribution of the scattering around the satellite position. The satellite is clearly resolved, whereas the $(220)$ position is obscured by Currat--Axe spurions arising from Bragg scattering at the sides of the analyzer crystals. These features are marked by black circles in the $T=3$~K panel.
(f) Constant-energy maps integrated over $E=1.25$--$1.45$~meV, which provide a clearer view of the scattering around $(220)$. The maps confirm the temperature dependence inferred from panel (d), indicating qualitatively similar behavior of the integrated intensity at $(220)$ throughout the energy range from $0.3$ to $1.5$~meV.
}
\label{fig-Gaps}
\end{figure*}

To investigate whether the spiral structure is indeed the ground state of this Hamiltonian, we analyze the temperature dependence of the low-energy magnetic excitations measured using CAMEA. Figure~\ref{fig-Gaps} shows the magnetic scattering around the nuclear Bragg reflection $(220)$ and the incommensurate spiral-order satellite $(220)-\delta$ over the temperature range $T=2$--$100$~K. Figures~\ref{fig-Gaps}(a)--(d) show the energy dependence of the scattering intensity at these two reciprocal-space positions, while Figs.~\ref{fig-Gaps}(e) and \ref{fig-Gaps}(f) show constant-energy maps for two representative energy intervals. The measured energies are well below the magnetic bandwidth of approximately $25$~meV. We therefore use the low-energy intensity as a measure of the spectral weight within the spin-wave gap: a larger intensity in a given energy window indicates that more magnetic spectral weight is available at low energies, consistent with a smaller gap.

The incommensurate satellite $(220)-\delta$ [Figs.~\ref{fig-Gaps}(a) and \ref{fig-Gaps}(b)] exhibits its largest low-energy intensity, and hence its smallest apparent gap, at $T=31$~K, close to the spiral ordering temperature $T_s=25$~K. The constant-energy maps in Fig.~\ref{fig-Gaps}(e), integrated over $E=0.3$--$0.5$~meV, show that the liquid-like manifold of magnetic scattering is present for $T\geq31$~K. Just above $31$~K, the intensity along this manifold becomes increasingly concentrated along the $[110]$ direction. On cooling below this temperature, the ring-like distribution is suppressed, and the strongest scattering is concentrated at the spiral-order position $(1.37,1.37,0)$. This evolution is consistent with the opening of a gap at the ordering wave vector, which shifts the corresponding magnetic spectral weight above the energy window of the constant-energy maps.

A similar temperature dependence is observed at the commensurate $(220)$ reflection [Figs.~\ref{fig-Gaps}(c) and \ref{fig-Gaps}(d)], where the low-energy intensity is largest at $T=75$--$100$~K, near the FiM ordering temperature $T_C=90$~K. The intensity at $(220)$ is difficult to resolve in Fig.~\ref{fig-Gaps}(e) because of spurious scattering features, marked by black circles in the $T=3$~K panels. The higher-energy maps in Fig.~\ref{fig-Gaps}(f), integrated over $E=1.25$--$1.45$~meV, provide a clearer view of this reflection. As shown in Figs.~\ref{fig-Gaps}(b) and \ref{fig-Gaps}(d), the temperature dependence is qualitatively similar across the measured low-energy range, from $0.3$ to $1.5$~meV. The opening of a gap at the commensurate position also supports a magnetic origin for the sharp dispersion cones, rather than an interpretation in terms of phonon scattering.

\subsection{Relationship between the FiM and spiral fluctuations}

The distinct temperature dependences of the low-energy spectral weight at the commensurate and incommensurate positions suggest that the FiM and spiral orders in \cco develop largely independently. In particular, the measurements do not reveal a clear signature of the precursor FiM order driving the development of the spiral order through an entropy-related mechanism. This behavior differs from that reported for \tbmno, discussed in Sec.~\ref{sec:intro}, where single-ion anisotropy favors one of the two magnetic irreps constituting the spiral order. The resulting separation between the onset temperatures of the two irreps produces an intermediate temperature range in which the system follows a trajectory through the free-energy landscape before the full magnetic moment develops on every Mn site. Type-II multiferroics in which two irreps condense at nearly the same temperature are relatively uncommon. Examples include RbFe(MoO$_4$)$_2$~\cite{KLHG07} and a special point in the phase diagram of doped Ni$_3$V$_2$O$_8$~\cite{LLCS16}. A resolvable temperature separation between the two irreps in \cco would therefore provide evidence that anisotropic interactions influence the selection of the spiral ground state.

The cubic crystal symmetry of \cco does not favor a particular spin direction through conventional single-ion anisotropy. Nevertheless, an effective anisotropy associated with the precursor FiM order could, in principle, influence the subsequent spiral ordering. This possibility is worth considering because the FiM phase has fully ordered moments and develops at a temperature approximately four times higher than the spiral phase. However, our measurements provide no clear evidence for such an influence. In particular, the spin-wave cones associated with the FiM fluctuations are gapped at low temperatures, placing them outside the low-energy range in which they could hybridize with the quasielastic fluctuations of the liquid-like spiral manifold. The two types of fluctuations do not visibly merge until energies of approximately $6$--$8$~meV [Fig.~\ref{fig-INS}(e) and \ref{fig-INS}(f)], corresponding to a thermal energy scale of roughly $70$--$90$~K. A similar merging of the fluctuations is observed in the CAMEA data at $T=75$--$100$~K [Figs.~\ref{fig-Gaps}(e) and \ref{fig-Gaps}(f)]. These temperatures are close to $T_C$, suggesting that the coupling between the two types of fluctuations may be relevant to the development of the FiM order. In contrast, near the onset of the spiral order, the FiM fluctuations remain too strongly gapped to have a substantial effect on the low-energy spiral fluctuations.

Furthermore, the spiral structure identified experimentally is also the ground-state configuration of the magnetic Hamiltonian determined from the high-energy part of the spin-wave spectrum. Thus, the three Heisenberg exchange interactions included in our model are sufficient to reproduce the observed spiral structure, without requiring additional interactions to select its configuration. Taken together, these results support the classical description of spinels developed by Lyons \textit{et al.}~\cite{Lyons:1962}, in which the lowest-energy configuration is selected along the $[110]$ direction from a degenerate manifold of states near the Brillouin-zone boundary. Our measurements therefore favor the interpretation that the observed spiral is the ground state of the exchange Hamiltonian, rather than an intermediate or metastable state selected by the precursor FiM order.

\subsection{Temperature dependence of the spiral-order parameters}

To further investigate whether the two irreps constituting the spiral order develop at distinct temperatures, we performed additional neutron-diffraction measurements at two inequivalent magnetic reflections in the $HHL$ scattering plane. Such a separation could indicate that anisotropic interactions favor one irrep over the other and thereby influence the selection of the spiral structure. The measurements were carried out using the TASP triple-axis spectrometer at SINQ, PSI, with a fixed final wave vector $k_f=1.97$~\AA$^{-1}$. We used a smaller sample of mass $39.7$~mg, cut into a rectangular prism from a larger single crystal.

\begin{figure*}[t]
\includegraphics[width=0.95\textwidth]{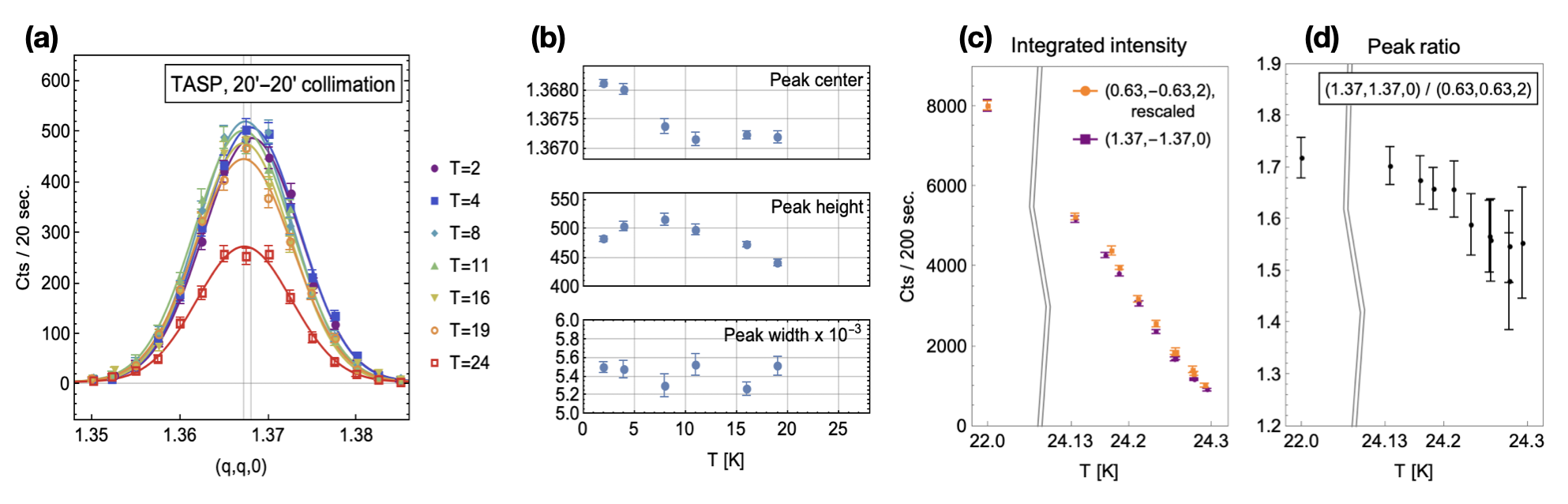}
\caption{
Temperature-dependent neutron-diffraction measurements of the spiral-order satellite reflection $(220)-\delta$.
(a) Elastic scans along the $[q,q,0]$ direction, measured with narrow beam collimation. The gray vertical lines indicate the range of peak-center positions obtained between $T=2$ and $24$~K.
(b) Peak position, height, and width extracted from fits to the scans. Error bars represent the standard errors of the fitted parameters.
(c) Integrated intensities of rocking scans across the two magnetic satellite reflections $(220)-\delta=(1.37,1.37,0)$ and $(002)+\delta=(0.63,0.63,2)$, measured near the spiral ordering temperature $T_s$, and (d) the ratio of these intensities. At each temperature, the sample was allowed to equilibrate before the two reflections were measured sequentially. A temperature-dependent change in the intensity ratio would indicate a change in the relative contributions of the two irreps to the spiral structure, potentially arising from their ordering at different temperatures.
The fitted critical exponents are $0.320\pm0.013$ for $(1.37,1.37,0)$ and $0.316\pm0.019$ for $(0.63,0.63,2)$.
}
\label{fig-neutron-tasp-unpol}
\end{figure*}

Figure~\ref{fig-neutron-tasp-unpol}(a) shows the temperature dependence of radial $\mathbf{Q}$ scans across the satellite reflection $(220)-\delta=(1.37,1.37,0)$. From these scans, we extracted the peak position, height, and width, as shown in Fig.~\ref{fig-neutron-tasp-unpol}(b). These quantities remain nearly unchanged for $T\leq24$~K: the peak position changes by only $0.07\%$, while no measurable change in the peak width is observed. Figures~\ref{fig-neutron-tasp-unpol}(c) and \ref{fig-neutron-tasp-unpol}(d) show the integrated intensities of the two inequivalent magnetic reflections, $(220)-\delta=(1.37,1.37,0)$ and $(002)+\delta=(0.63,0.63,2)$, and their intensity ratio, respectively.

The two irreps contribute differently to the magnetic structure factors at these inequivalent reflections. Consequently, if one irrep develops before the other, their relative contributions should change the intensity ratio as a function of temperature. Our measurements suggest that any such change is confined to a narrow interval of approximately $0.01$~K around the spiral ordering temperature. This interval is negligible compared with the temperature scales associated with the development of either long-range magnetic order. Moreover, the critical exponents obtained for the two reflections are very similar: $0.320\pm0.013$ for $(1.37,1.37,0)$ and $0.316\pm0.019$ for $(0.63,0.63,2)$. These results provide no evidence for a substantial temperature separation between the two irreps and distinguish \cco from \tbmno, where the two irreps order more than $10$~K apart, and from Ni$_3$V$_2$O$_8$, where the separation is approximately $3$~K~\cite{LLCS16}. We therefore find no evidence for an extended intermediate-temperature regime in which only one of the two irreps is ordered.

\section{Discussion}

\subsection{Microscopic origin of the magnetic exchange interactions}

Our combined experimental and computational results establish a minimal magnetic Hamiltonian for \cco, comprising three dominant nearest-neighbor exchange interactions: Cr--Cr ($\jbbm=3.6$~meV), Co--Cr ($\jabm=2.8$~meV), and Co--Co ($\jaam=0.8$~meV) couplings. These three interactions provide a quantitative description of the magnetic excitations over the entire measured energy range.
The microscopic origin of this relatively simple Hamiltonian is clarified by our first-principles calculations. The magnetic force theorem identifies the three nearest-neighbor interactions as the dominant exchange couplings, while further-neighbor interactions are generally negligible. In particular, the next-nearest-neighbor Cr--Cr interaction is close to zero, indicating that oxygen--oxygen orbital overlap does not generate appreciable long-range exchange pathways in \cco. Although the empirical Hubbard parameters enhance selected further-neighbor interactions, including the third-neighbor Cr--Cr coupling, these remain substantially weaker than the three dominant nearest-neighbor interactions. This establishes the short-range character of the magnetic Hamiltonian and rules out the intrinsic frustration of the Co diamond sublattice associated with significant next-nearest-neighbor interactions.

An important outcome of our calculations is the identification of the Hubbard parameters required to reproduce the experimental magnetic exchange interactions. The \textit{ab initio} Hubbard parameters systematically underestimate the exchange constants, and the agreement between the MFT and $\Delta E$ method demonstrates that this discrepancy originates primarily from the underlying DFT+$U$ description rather than from the choice of exchange-parameter evaluation method. By optimizing the Hubbard parameters against all three experimental exchange constants simultaneously, we identify $U_\mathrm{Co}=4.3$~eV and $U_\mathrm{Cr}=2.0$~eV as the optimal values. Remarkably, these parameters also improve the agreement with independent electronic-structure observables, including the experimental XPS spectrum and band gap. The resulting description therefore provides a consistent account of both the electronic structure and magnetic interactions of \cco.

\subsection{Origin of magnetic frustration and spiral order}

The interplay between the three nearest-neighbor exchange interactions provides a microscopic explanation for the unusual magnetic excitations and spiral ground state of \cco. In particular, the competition between the two largest antiferromagnetic interactions, $\jbbm$ and $\jabm$, generates magnetic frustration in the spinel lattice. This competition produces a liquid-like manifold of low-energy magnetic configurations near the antiferromagnetic zone boundary, consistent with the extended magnetic scattering observed in our inelastic neutron-scattering measurements.
This mechanism distinguishes \cco from other materials in which similar liquid-like manifolds have been discussed in terms of spiral spin liquids. In those systems, magnetic frustration is often associated with competing interactions within the diamond sublattice. In \cco, by contrast, our first-principles calculations establish that further-neighbor interactions within the Co sublattice are negligible. The frustration instead originates primarily from the competition between the Cr--Cr and Co--Cr nearest-neighbor interactions. Thus, the spinel geometry provides a different microscopic route to the formation of a liquid-like manifold of magnetic states.

The relationship between this manifold and the experimentally observed spiral ground state can be understood by considering the classical magnetic phase diagram. Our LSWT analysis shows that the large antiferromagnetic $\jbbm$ and $\jabm$ favor mutual tilting of the spins within the Cr and Co sublattices. The resulting ground-state configuration is close to the classical spiral solution for $1/u\approx 0.6$, as expected from the relative strengths of these two exchange interactions.
This comparison also provides an answer to the question of spiral stability raised in earlier studies. The experimentally observed spiral wavevector lies within the liquid-like manifold of magnetic configurations. We therefore propose that the spiral ground state is selected from this manifold through the classical mechanism, which favors an energy minimum along the [110] direction. The magnitude of the selected wavevector can consequently extend beyond that predicted by the classical solution alone, while remaining compatible with the available low-energy configurations. The coexistence of a frustration-induced manifold and a classical mechanism selecting a specific propagation direction thus provides a distinctive route to spiral magnetic order in \cco.

\subsection{Stability and tunability of the multiferroic ground state}

An alternative scenario proposed for understanding spiral magnetic order in \cco involves the role of the FiM precursor phase. In this picture, the magnetic order established at higher temperatures could generate an effective spin anisotropy and associated entropy contributions that favor the subsequent spiral transition. Our experimental observations, however, provide no evidence for such a mechanism being responsible for the stabilization of the spiral ground state.
In particular, the anisotropy gaps associated with the FiM and spiral ordering wavevectors develop at distinct positions in reciprocal space. By the time the spiral wavevector becomes favorable within the liquid-like manifold, the FiM fluctuations are already well separated from it in reciprocal space. Furthermore, we find no evidence that the two magnetic irreducible representations constituting the spiral order develop at different temperatures. These observations do not support a scenario in which the precursor FiM order generates the anisotropy responsible for selecting the spiral state. Instead, our results indicate that the spiral configuration is the ground state of the magnetic interaction Hamiltonian itself, rather than an entropy-stabilized state driven by the precursor order. This distinguishes \cco from other type-II multiferroics in which entropic contributions associated with competing magnetic phases play an important role in stabilizing the low-temperature multiferroic state.

The intrinsic stability of the spiral ground state has important implications for controlling the multiferroic properties of \cco. At the same time, our calculated magnetic phase diagram indicates that the system lies relatively close to competing magnetic phases, suggesting that its ground state could be manipulated through external perturbations. In particular, strain or chemical substitution could modify the relative strengths of the $\sigma$--$\pi$ and $\pi$--$\pi$ superexchange contributions to $\jbbm$, thereby shifting the balance between spiral and FiM order. Such a possibility is particularly relevant in epitaxial thin films, where substantial lattice distortions can be introduced, as previously investigated in Refs.~\cite{Heuver:2015, Windsor:2017}.
Importantly, the fact that the spiral state is the ground state of the magnetic Hamiltonian, rather than being stabilized primarily by entropy, suggests that it can remain robust against moderate structural perturbations. This combination of an intrinsically stable spiral ground state and proximity to competing magnetic phases makes \cco a promising system for investigating the controlled manipulation of magnetic order and, consequently, its associated ferroelectric polarization. The magnetic Hamiltonian established here provides a quantitative starting point for exploring such possibilities.

\section{Conclusions}

We have combined inelastic neutron scattering, linear spin-wave theory, and first-principles calculations to establish the magnetic exchange Hamiltonian of \cco and elucidate the microscopic origin of its spiral multiferroic ground state. Our main conclusions are threefold.
First, the magnetic excitations are quantitatively described by a minimal Heisenberg Hamiltonian containing only three dominant nearest-neighbor interactions: antiferromagnetic Cr--Cr, Co--Cr, and Co--Co couplings of $\jbbm=3.6$~meV, $\jabm=2.8$~meV, and $\jaam=0.8$~meV, respectively. Our first-principles calculations establish the short-range character of these interactions and identify empirical Hubbard parameters that simultaneously reproduce the experimental exchange constants and improve the description of the electronic structure.
Second, the competition between the Cr--Cr and Co--Cr interactions generates a liquid-like manifold of frustrated magnetic configurations near the antiferromagnetic zone boundary. The spiral ground state emerges through the selection of a specific propagation direction within this manifold, providing a distinct mechanism for spiral order in \cco that does not rely on intrinsic frustration of the Co diamond sublattice.
Third, our experimental results indicate that the spiral ground state is intrinsically stabilized by the magnetic interaction Hamiltonian rather than by entropy-driven effects associated with the FiM precursor phase. Its proximity to competing magnetic phases nevertheless suggests opportunities for controlling the magnetic order through strain or chemical substitution, potentially enabling the manipulation of ferroelectricity.

Beyond \cco, our findings highlight a broader route to magnetic frustration and spiral order in multisublattice magnets, in which competing intersublattice exchange interactions generate extended manifolds of low-energy magnetic configurations without requiring frustration within an individual magnetic sublattice. Establishing the microscopic origin of these interactions through the combination of neutron scattering and first-principles calculations provides a predictive framework for identifying and manipulating such magnetic states. In particular, the interplay between competing magnetic phases offers opportunities to engineer multiferroic properties through structural and chemical control of exchange interactions. This provides a promising direction for the development of tunable magnetoelectric materials, in which magnetic order and electric polarization can be controlled through external perturbations such as epitaxial strain.

\section*{Acknowledgments}

We thank Luca Binci and Nicola Marzari for fruitful discussions.
This research was supported by the Swiss National Science Foundation (SNSF) under Grant No.~200021-184983 (M.K.)
D.W.T. acknowledges funding from the European Union's Horizon 2020 research and innovation programme under the Marie Skłodowska-Curie grant agreement No 884104 (PSI-FELLOW-III-3i).
F. dos S. and I.T. acknowledge support from the NCCR MARVEL, a National Centre of Competence in Research, funded by the Swiss National Science Foundation (Grant No.~205602). E.B. and I.T. acknowledges support from the Swiss National Science Foundation (Grant No.~200021-227641 and No.~200021-236507). T.K. acknowledges funding from JSPS KAKENHI Grants No. JP21H04436 and JP25H00392.
Computer time was provided by the Swiss National Supercomputing Centre (CSCS) under project No.~lp18, s1326, s1335, and PSI-CSCS-LP16.

Use of AI tools: ChatGPT (GPT-6, OpenAI) was used for light language editing to improve the clarity, grammar, and readability of the manuscript. All AI-generated suggestions and modifications were carefully and critically reviewed by the authors, who take full responsibility for the final content of the manuscript.

\section*{Data availability statement}

The data used to produce the results of this work will be available on the Materials Cloud Archive prior to the publication~\cite{MaterialsCloudArchive2026}.

\appendix

\section{Experimental details}
\label{sec:expt_details}

INS experiments were performed using the MERLIN spectrometer at ISIS (UK) and the CAMEA spectrometer at SINQ (PSI). Single crystals of CoCr$_2$O$_4$ used in the experiments were grown by the floating zone method using a Xenon-lamp floating-zone furnace at the Institute for Solid State Physics, University of Tokyo. For both INS experiments, a 2.96~g sample was mounted in the primary HK0 scattering plane between aluminum straps and secured with GE varnish. The CAMEA data were projected and analyzed using Mjolnir \cite{Lass:2020}, whereas the MERLIN data were analyzed using Horace \cite{Ewings:2016}.

The spin-wave dispersion observed at MERLIN was modelled using the SpinW software package (version 3.1) in Matlab \cite{Toth:2015}. The calculations were performed using a magnetic supercell of $3 \times 3 \times 1$, corresponding to a propagation wavevector of $Q=(0.67,0.67,0)$, which approximates the experimentally determined wavevector $Q=(0.63,0.63,0)$. To obtain the LSWT solutions, it is essential to ensure that the magnetic configuration is a ground state of the Hamiltonian before calculating the spin-wave spectrum. Since the experimentally observed spin spiral is not necessarily a ground state of the model Hamiltonian, we first defined the Hamiltonian given in Eq.~\eqref{eq:heisenberg_hamiltonian_0} and then optimized the magnetic configuration using the \textit{optmagsteep} method implemented in SpinW. The resulting optimized magnetic configuration was subsequently used to calculate the spin-wave dispersion and INS intensity. A constant energy broadening of 3~meV was applied to account approximately for the instrumental resolution of the MERLIN spectrometer. Constant-energy projections of the calculated spectra were obtained by importing the SpinW object into Horace \cite{Ewings:2016}.

For the neutron diffraction experiments, a 39.7~mg sample was mounted in an aluminum clamp and secured by applying a small uniaxial pressure.

\section{Computational details}
\label{sec:comput_details}

All calculations are performed using the \textsc{Quantum ESPRESSO} distribution~\cite{Giannozzi:2009, Giannozzi:2017, Giannozzi:2020}. Ground-state calculations are carried out using the \textsc{PW} code~\cite{Giannozzi:2009}, within spin-polarized DFT using the generalized-gradient approximation (GGA) with the PBEsol parametrization~\cite{Perdew:2008} for the exchange-correlation functional, supplemented by the Hubbard $U$ correction (DFT+$U$)~\cite{Anisimov:1991, Dudarev:1998, Campo:2010}. We use scalar-relativistic pseudopotentials from the SSSP library, version 1.1 (efficiency)~\cite{Prandini:2018}. Unless otherwise stated, the plane-wave expansion of the Kohn--Sham wavefunctions and the representation of the charge density and potentials are controlled by kinetic-energy cutoffs of 65 and 780~Ry, respectively. The Brillouin zone of the 56-atom unit cell is sampled using a $\Gamma$-centered $4 \times 4 \times 4$ $\mathbf{k}$-point grid, and the ferrimagnetic (FiM) ordering is imposed. Spin--orbit coupling is neglected. Self-consistency is achieved when the total-energy difference between successive iterations is below $10^{-10}$~Ry, using Gaussian smearing with a width of 0.005~Ry.

All DFT+$U$ calculations, including the evaluation of the \textit{ab initio} Hubbard parameters and the systematic $U$ scan, are performed using the experimental lattice parameter and oxygen coordinate. This ensures that the dependence of the calculated exchange interactions on the Hubbard parameters is not entangled with structural relaxation effects. The resulting magnetic moments range from 2.6 to 2.8~$\mu_\mathrm{B}$ for Co and from 2.9 to 3.1~$\mu_\mathrm{B}$ for Cr.

The \textit{ab initio} Hubbard $U$ parameters are calculated using DFPT~\cite{Timrov:2018, Binci:2023}, as implemented in the \textsc{HP} code~\cite{Timrov:2022}. L\"owdin-orthogonalized atomic orbitals are used as Hubbard projectors~\cite{Lowdin:1950}. The Brillouin zones are sampled using uniform $\Gamma$-centered $\mathbf{k}$- and $\mathbf{q}$-point grids of $4 \times 4 \times 4$ and $2 \times 2 \times 2$, respectively. The resulting \textit{ab initio} Hubbard parameters, together with the empirically optimized values obtained from the exchange-parameter scan, are reported in Table~\ref{tab-uvpars}.

\begin{table}[h]
\centering
\renewcommand{\arraystretch}{1.2}
\begin{tabular}{ccc}
\hline\hline
                 & \textit{Ab initio} & Empirical\\
\hline
$U_\mathrm{Co}$  & 6.0 & 4.3 \\
$U_\mathrm{Cr}$  & 6.0 & 2.0 \\
\hline\hline
\end{tabular}
\caption{Hubbard $U$ parameters (in eV) for the Co-$3d$ and Cr-$3d$ states in \cco. The \textit{ab initio} values are calculated using DFPT, while the empirical values are optimized against the experimental magnetic exchange interactions.}
\label{tab-uvpars}
\end{table}

The magnetic exchange interactions are calculated using two complementary approaches: the $\Delta E$ method based on four-state mapping and the MFT method, both evaluated on top of the DFT+$U$ ground state. MFT calculations are performed using the TB2J code (version 0.9.12.26)~\cite{He:2021}. For this purpose, maximally localized Wannier functions (MLWFs) are generated using the \textsc{Wannier90} code (version 3.1.0)~\cite{Pizzi:2020}, including Co-$3d$, Cr-$3d$, and O-$2p$ states. This results in a total of 248 MLWFs constructed from 472 Kohn--Sham states. For the Wannierization and MFT calculations, the Brillouin zone is sampled using a $\Gamma$-centered $8 \times 8 \times 8$ $\mathbf{k}$-point grid for the Wannierization and a $10 \times 10 \times 10$ grid for the MFT calculations.


%

\end{document}